\documentclass[sigconf,nonacm]{acmart}

\usepackage{latexml}
\usepackage{pifont}
\usepackage{multirow}
\usepackage{tabularx}
\usepackage{tikz}
\usetikzlibrary{arrows.meta,calc}
\usepackage{subcaption}
\usepackage{cleveref}
\usepackage{listings}
\usepackage{xcolor}
\usepackage{amsmath,amsthm}
\usepackage[most]{tcolorbox}%
\usepackage{enumitem}
\usepackage{xspace}
\usepackage[table]{xcolor}
\usepackage{graphicx} 

\definecolor{fgKeyword}{RGB}{0,92,184}   
\definecolor{fgRule}{RGB}{110,110,110}   
\definecolor{fgFrame}{RGB}{220,220,220}  

\setlist{leftmargin=*}

\newtcolorbox{mybox}{
  colback=blue!5!white,
  colframe=blue!75!black,
  boxrule=0.8pt,
  arc=4pt,
  left=6pt,
  right=6pt,
  top=6pt,
  bottom=6pt,
  width=\columnwidth,
  enhanced,
}

\newcommand{\stitle}[1]{\smallskip\noindent\textbf{#1}}

\definecolor{blue}{HTML}{5383EC}
\newcommand{\red}[1]{\textcolor{red}{#1}\xspace}

\definecolor{orange}{RGB}{230,126,34}   
\definecolor{teal}{RGB}{26,188,156}     

\theoremstyle{definition} 

\theoremstyle{plain} 

\theoremstyle{remark} 

\usepackage{listings}
\usepackage{xcolor}

\lstdefinestyle{flowguardBase}{
  basicstyle=\ttfamily\small,
  columns=fullflexible,
  keepspaces=true,
  showstringspaces=false,
  breaklines=true,
  frame=single,
  rulecolor=\color{fgFrame},
  xleftmargin=0.6em,
  xrightmargin=0.6em,
  aboveskip=0.6\baselineskip,
  belowskip=0.6\baselineskip,
  framexleftmargin=0.4em,
  framexrightmargin=0.4em,
  framextopmargin=0.35em,
  framexbottommargin=0.35em,
}

\lstdefinelanguage{flowguard}{
  sensitive=true,
  morekeywords={SOURCE,SINK,DIMENSION,CONSTRAINT,ON,FAIL,REMOVE,KILL,HUMAN,LLM,INVALIDATE,UDF},
  keywordstyle=\color{fgKeyword}\bfseries,
  morestring=[b]',
}

\lstdefinelanguage{flowguardbnf}{
sensitive=true,
morekeywords={SOURCE,SINK,DIMENSION,CONSTRAINT,ON,FAIL,REMOVE,KILL,HUMAN,LLM,INVALIDATE,UDF},
keywordstyle=\color{fgKeyword}\bfseries,
alsoletter={<>:=|,?()},
literate=
  {::=}{{\textcolor{fgRule}{::=}}}3
{|}{{\textcolor{fgRule}{|}}}1
{,}{{\textcolor{fgRule}{,}}}1
{?}{{\textcolor{fgRule}{?}}}1
{(}{{\textcolor{fgRule}{(}}}1
{)}{{\textcolor{fgRule}{)}}}1
{<}{{\textcolor{fgRule}{<}}}1
{>}{{\textcolor{fgRule}{>}}}1
,
}

\lstnewenvironment{FlowGuardBNF}
{\lstset{style=flowguardBase,language=flowguardbnf}}
{}

\lstnewenvironment{FlowGuardExample}
{\lstset{style=flowguardBase,language=flowguard}}
{}

\newif\ifreviewchanges
\reviewchangesfalse

\AtBeginDocument{%
  }

\setcopyright{none}
\renewcommand\footnotetextcopyrightpermission[1]{}

\newcommand{\sys}{BranchBenchV2\xspace}

\begin{document}

\title[BranchBenchV2]{\sys for Agentic Data Workloads}

\newcommand{\affmark}[1]{\textsuperscript{\normalfont #1}}
\author{Elaine Ang\affmark{1}, Sam Weldon\affmark{1}, In Keun Kim\affmark{1},
  Dhiaa Mejdi\affmark{2}, Hamdaan Fysudeen\affmark{1}, Haonan Wang\affmark{1},
  Kostis Kaffes\affmark{1}, Eugene Wu\affmark{1}}
\affiliation{%
  \global\csname @ACM@citypresenttrue\endcsname
  \global\csname @ACM@countrypresenttrue\endcsname
  \institution{\affmark{1}Columbia University \qquad \affmark{2}Independent Researcher}
  \{ra3448, sw3927, ik2619, hf2540, hw2983\}@columbia.edu,
  dhiaa.mejdi@enis.tn, \{kkaffes, ewu\}@cs.columbia.edu}

%
%
%
%
%
%
%

\renewcommand{\shortauthors}{Ang et al.}

\begin{abstract}
Autonomous agents increasingly modify databases while executing tasks. They
  explore alternative courses of action, make speculative changes, and can
  introduce errors. These behaviors create workloads centered on managing
  alternative database states, placing new demands on existing systems and
  motivating new data management architectures. Conventional benchmarks largely
  assume a single evolving database state, limiting their ability to assess
  these workloads or guide the development of systems that support them.

  We present \sys, a benchmark for database branching in agentic workloads.\footnote{All code and documentation are available at \url{https://github.com/branch-bench/BranchBench2}.}
  A common Git-like API exposes branch and data operations across all
  evaluated backends. An end-to-end macrobenchmark instantiates six
  representative scenarios spanning agent training, context management,
  multi-agent collaboration, software development, incident recovery, and data pipelines.
  It assesses workflow correctness, wall-clock elapsed time, and resource usage. 
  Controlled microbenchmarks over the same interface measure individual branch and data operation costs. We evaluate seven branchable OLTP and HTAP systems from industry and academia.

  Our evaluation reveals substantial differences in branching semantics and
  performance. It also shows that fast branch creation alone does not establish
  suitability for agent workloads: history manipulation, reconciliation, and ordinary data processing
   all determine end-to-end cost and correctness.
\end{abstract}

\maketitle

\section{Introduction}
\label{sec:intro}
Agents increasingly change schemas, update records, and test transformations on persistent data~\cite{ang2026agenticdataenvironments,obrien2026writeaccess}. Their multi-step behavior can be inconsistent or error-prone~\cite{yao2024taubenchbenchmarktoolagentuserinteraction}, motivating feedback and exploration~\cite{shinn2023reflexion,zhou2024lats}. Exploring changes to database or system state requires isolated branches that can be evaluated, combined, or discarded~\cite{ang2026agenticdataenvironments,xu2026statefork,wang2026forkexplorecommit,liu2026overlords}.


A conventional data system, however, manages only one writable state, so supporting this exploration requires \emph{data system branching}, the ability to create independently writable states and manage their evolution.
The demands on branching vary by workflow.
Reinforcement learning (RL) training spawns many short-lived rollouts from one environment, a development agent keeps a few long-lived branches that change data and schema, and multi-agent systems make conflicting changes that must be reconciled.
These workflows differ both in how they branch and in the semantics they require, from isolation to conflict-aware merges.

Branchable data systems are equally varied.
They implement branching across the stack, from copy-on-write storage volumes~\cite{xata-cow-2026,tiger-forks-2025},  versioning inside the engine~\cite{tardisdb2019,matrixone-branching}, to query rewriting~\cite{orpheusdb,chronos2026}.
The choice determines its branching capabilities and its costs.
Neon, for example, can branch from any point in the WAL but cannot merge~\cite{neon-pageserver}, while Dolt merges cell-by-cell but pays for versioning per read and write~\cite{dolt-prolly}.
Choosing a system requires considering these trade-offs, resource availability, and workload needs.

Yet practitioners have no informed ways to make these choices.
Database benchmarks~\cite{tpcc,tpch,Cooper2010BenchmarkingCS} measure transactions and queries against a single database state, and agent benchmarks~\cite{liu2025agentbenchevaluatingllmsagents,yao2024taubenchbenchmarktoolagentuserinteraction} evaluate the agent's capabilities rather than the data system itself.
Neither captures what makes branching costly or what makes it correct, which leaves three requirements for a branching benchmark.

\begin{enumerate}[leftmargin=*]
\item \emph{Express workloads as evolving relationships among states.}
Branch costs depend on how many branches share a parent, the age of their branch points, their divergence, and retained history.
Running a conventional benchmark separately on each branch measures independent databases rather than the forking, divergence, reconciliation, and reclamation that branching adds.

\item \emph{Enable apples-to-apples evaluation across systems.}
Missing operations and inconsistent semantics can make performance comparisons misleading, even when operations report success. Excluding such systems leaves few to compare. A benchmark must check precise semantics, simulate missing behavior through adapters where possible, and report unsupported operations and correctness violations.

\item \emph{Attribute costs separately to branch and data operations.}
Designs trade branch costs against data costs, and workflows vary in their mix. Explaining performance under different mixes requires individual-operation microbenchmarks and separate branch and data costs in realistic scenarios, related to end-to-end performance.
\end{enumerate}

\noindent This paper presents \sys{}\footnote{The practical value of agentic branching benchmarks~\cite{ang2026branchbenchaligningdatabasebranching} is already evident: branching workloads have been used or adapted to evaluate Dolt, Bauplan, Chronos, and MatrixOne~\cite{son2026branchbench,tagliabue2026branches,chronos2026,gou2026git4datadatabasenativeversioncontrol,matrixoriginBranchBenchResults}, and findings from such evaluations have motivated query-optimizer improvements in Doltgres~\cite{cor2026branchbench}.
}, a benchmark for database branching in agentic workloads.
\sys{} holds the workload fixed and varies the data system.
For requirement (1), seeded drivers replay six agent scenarios with concurrent workers and a tunable scale factor, avoiding confounding from live agent behavior.
For requirement (2), all drivers use the common API with well-defined semantics (\S\ref{sec:branch-operations}).
Adapters classify operations as native, simulated, or unsupported. Native-only and simulation-enabled runs distinguish system capabilities from adapter-assisted performance; invariant checks detect and report state deviations.
For requirement (3), the driver measures every API call, separates branch and data costs, and tracks storage through garbage collection and branch deletion. A microbenchmark isolates each common API operation under controlled conditions.

Six scenarios from current agent practice exercise branch state and history
management (\S\ref{sec:workload}): RL rollouts (S1) create hundreds of
short-lived branches; software development (S4) retains feature branches
through schema changes and repeated rebases. Together they cover every
branch operation, including historical access and conflict reconciliation.

Varying branch management, reads and writes, schema management, and
concurrent production traffic (S4--6) reveals within-branch costs and
interference with ongoing work, indicating each system's suitability for
specific agent workloads.


We survey 20 branchable data systems that implement branching across five layers, from copy-on-write volumes to query rewriting (\S\ref{sec:taxonomy}).
We evaluate seven representative OLTP and HTAP engines that cover every layer: PostgreSQL~18's reflink-based database clone (\texttt{file\_copy}) as a filesystem-level baseline, Neon (page and log storage), Dolt and Doltgres (storage engine), SeekDB and MatrixOne (table metadata), and Chronos (query layer).
We find the following:

\emph{Systems agree on creating branches but not on comparing or reconciling them.}
\texttt{branch}, \texttt{commit}, and \texttt{delete} are native on all six systems with native branching support, but only Dolt and Doltgres natively provide \texttt{diff} and \texttt{merge} with the expected semantics.
SeekDB, MatrixOne, and Chronos offer primitives under those names with different guarantees.
merge is two-way on SeekDB, restricted to rows on MatrixOne, and fails under schema branching on Chronos, and all three native diffs miss schema changes.
With native operations alone, only Dolt completes all six scenarios correctly, Doltgres fails one due to a bug, MatrixOne completes one, and the other four systems complete none.
Simulating the missing operations in the adapter lets Neon, MatrixOne, and \texttt{file\_copy} complete all six, but some gaps require system-level modifications. 
 
\emph{Fast branch creation does not predict end-to-end performance.}
Creating a branch takes milliseconds on Dolt and seconds on Neon, and this ordering roughly predicts end-to-end time in the branch-dominated scenarios (S2--S4).
In the data-dominated scenarios, the optimizations that support cheap branching also penalize query performance, and the ordering nearly inverts (with the exception of Neon, whose slow branching overhead dominates its performance across the scenarios).

 
\emph{Operations that are cheap in isolation may not stay cheap as databases, histories, or concurrency grow.}
Merging a fixed 100 rows per side slows with database size on MatrixOne, Neon, SeekDB, and \texttt{file\_copy}, but not on Dolt, Doltgres, or Chronos.
Dolt's native rebase, which replays commits, slows as the branch's history lengthens.
MatrixOne deletes a single branch faster than Neon but serializes concurrent deletions, so a batch of 16 takes 37--68\,s.
For agent workloads, a system should therefore be chosen by its requirements and by how that workload's mix of branch and data operations scales, not by branch-creation speed alone.

The paper makes the following contributions:
\begin{itemize}[leftmargin=*]
\item \textbf{A characterization of data branching.}
We define the semantics of branching operations in data systems and survey 20 systems across five implementation layers (\S\ref{sec:taxonomy}).
\item \textbf{Agent-derived workloads.}
We present six scenarios that capture distinct branch shapes from the agent lifecycle, with data and branch work tunable independently (\S\ref{sec:workload}).
\item \textbf{A cross-system benchmark.}
We build a scenario-based macrobenchmark and an operation-based microbenchmark over the common API, with adapters that classify each operation as native, simulated, or unsupported, invariant checks that define correct outcomes, and a harness that attributes time and storage to branch and data operations (\S\ref{sec:benchmark}).
\item \textbf{An empirical study.}
We evaluate seven systems spanning all five layers for correctness, per-operation cost, and end-to-end performance, and identify where their semantics diverge and where their costs arise (\S\ref{sec:evaluation}).
\end{itemize}

\section{Branching preliminaries}
\label{sec:anatomy}
\label{sec:taxonomy}

This section defines the \sys API we evaluate.
We first define branching and branch histories by adapting Git's model, and illustrate where data systems depart from Git (\S\ref{sec:branch-model}).
We then specify the operations \sys{} measures and the semantics it expects of each (\S\ref{sec:branch-operations}). Finally, we survey how 20 systems implement branching and how they inform our benchmark design (\S\ref{sec:where-branching}).

\subsection{Branches and branch histories}
\label{sec:branch-model}
 
\stitle{The Git model.}
Git records a repository's evolution as a history of \emph{commits}. Each commit is an immutable snapshot that points to its parent commit, or to two parents after a merge.
A \emph{branch} is a named, mutable reference to one commit, its \emph{head}, which advances as new commits are made on the branch.
Creating a branch thus writes a single reference, and a branch diverges from its parent only when either receives new commits.
Users create branches, record commits, reset a branch to an earlier commit, compare commits with \texttt{diff}, and integrate one line of work into another with \texttt{merge} or \texttt{rebase}.
Branchable data systems adopt this model to different degrees: some expose Git's operations directly over relational data~\cite{dolt-intro}, while others only offer a subset, centered on branch creation and deletion~\cite{neon-intro}.
 
\stitle{Branches and commits.}
We carry this model over to data systems, starting with what a branch covers.
Git always branches an entire repository, whereas data systems branch at different granularities, from a single table to an entire server (Table~\ref{tab:taxonomy}).
A \emph{state} is the branched data and metadata, such as tables, schemas, and indexes, at one point in time.
A \emph{branch} is an identifiable, persistent state created from a parent state at a \emph{branch point}.
As with Git branches, and unlike read-only snapshots, the branch and its parent both remain writable, and writes on one branch are invisible to all others.
A \emph{commit} is an immutable, addressable state recorded from a branch, unaffected by later writes to that branch.
These definitions prescribe no storage mechanism: an implementation may share unchanged state across branches or copy it in full.
 
\stitle{Branch histories.}
A \emph{branch history} is the data-system counterpart of Git's commit graph: it holds a database's branches and retained commits, each linked to its \emph{parent}, the state it was created from.
When every state has a single parent, as when a history grows only through branching and committing, the history is a rooted tree.
A merge creates a state with two parents and turns the history into a DAG. 
Systems that record only the target as the parent, as a Git squash merge does, keep tree-shaped histories.
The history determines which states remain addressable and which can be reclaimed.
Its shape varies with the agent workflow (Figure~\ref{fig:shapes}).
 
\stitle{Data branching departs from Git} in four ways.
\emph{(1) Branches are live.}
Git edits happen in a private working copy and reach a branch only on commit, whereas a database branch is itself a live state that serves queries and transactions, often for many clients at once, and may need a client session or attached compute first.
\emph{(2) History does not need to come from commits.}
Git records history only through explicit commits and keeps every reachable one.
Data systems may instead reconstruct past states from their write-ahead logs, keep them only for a retention window, or keep none at all, so a branch can be created from another branch's current state without a commit.
\emph{(3) Comparison and integration operate on structured data.}
Git compares and merges files line by line, whereas data systems reconcile rows, cells, and schemas.
A merged state must also satisfy integrity constraints: two branches that insert different customers with the same email merge cleanly by key yet violate email uniqueness.
Data workloads may also join or aggregate across branches, which has no Git counterpart.
\emph{(4) Costs can grow with database size.}
Creating or deleting a Git branch writes one reference, and comparing commits costs time proportional to their differences.
Creating or deleting a database branch may copy data, provision compute, or reclaim storage, and comparing branches may scan whole tables when the system cannot locate the changed rows.

\subsection{\sys API}
\label{sec:branch-operations}
 
\sys{} evaluates eight branch operations that manipulate branch histories and \texttt{exec}, a general data operation that executes within  and across branches.  
For each, we state its inputs, its effect, and when \sys{} considers it complete.
The latter is needed because some systems finish work asynchronously, and we wish to time operations consistently across systems.
$s$ denotes a \emph{state reference} to a branch $b$ (its head) or a commit $c$.
 
\begin{itemize}[leftmargin=*]
  \item \texttt{branch($b$, $s$)} creates a branch named $b$ from state $s$. It completes when $b$ can serve a data query.
 
  \item \texttt{commit($b$)} records the head of branch $b$ as a commit $c$ and returns $c$.
  The commit reflects every transaction committed on $b$ before the call and is unaffected by later writes.
It completes when $c$ can be passed to \texttt{branch}, \texttt{reset}, or \texttt{diff}.
        Systems without native commits may implement it with a snapshot or a recorded log position if the result meets these semantics.
        Transaction commit keeps its ordinary database meaning.
 
  \item \texttt{reset($b$, $c$)} sets the head of $b$ to a commit $c$ in its history.  
        Writes made on the branch after commit $c$ are no longer visible from $b$, but remain addressable if a commit or another branch retains them.
        It completes when reads on $b$ observe $c$.
 
  \item \texttt{diff($s_1$, $s_2$)} compares two states directly, without reference to a common ancestor, and returns
        (i) \emph{schema differences}: tables and columns present in only one state, and columns whose types or constraints differ; and
        (ii) \emph{data differences}: for each table present in both states, the rows inserted (key only in $s_2$), deleted (key only in $s_1$), and updated (key in both, values differ), with before and after values for updated rows.
        Rows are identified by primary key; for keyless tables, data differences are the multiset difference of rows.
        Data differences cover only columns present in both states.
 
  \item \texttt{merge($b$, $s$, $\pi$)} performs a \emph{three-way merge} of the source state referenced by $s$ into the target branch $b$.
        It compares the source state and $b$'s head with their \emph{merge base}, their latest common ancestor, to identify each side's row and schema changes.
        The result preserves changes made on only one side and includes identical changes made on both sides once.
        A \emph{conflict} occurs when both sides changed the same row differently (including an update on one side and a delete on the other) or made incompatible schema changes.
        The policy $\pi$ resolves conflicts: \emph{abort} leaves $b$ unchanged and reports the conflicts, \emph{target-wins} keeps $b$'s version, and \emph{source-wins} takes $s$'s.
        In systems that retain merge parentage, $b$'s new head has the previous heads of $s$ and $b$ as parents.
        It completes when reads on $b$ observe the merged state.
        Because merges can violate constraints without conflicting, \sys{} validates each merged state against its expected contents and reports constraint violations separately.
\item \texttt{rebase($b$, $s$, $\pi$)} moves branch $b$ onto the head of $s$: the new head of $b$ equals $s$'s state with the changes made on $b$ since their merge base applied to it, and $s$'s head becomes the new merge base. Conflicts are defined as for \texttt{merge}, with $b$ as the target, and resolved by $\pi$. Whether $b$'s commits are replayed one by one or applied as one net change is left to the system. It completes when reads on $b$ observe the rebased state.
  \item \texttt{revert($b$, $c$, $\pi$)} undoes on branch $b$ the changes that commit $c$ introduced relative to its parent, and records the result as a new commit, so that unlike \texttt{reset} the history after $c$ is preserved.
        A conflict occurs when a row or schema element changed by $c$ was changed again after $c$, and $\pi$ resolves it.
        It completes when reads on $b$ observe the reverted state.
 
  \item \texttt{delete($s$)} removes the branch or commit $s$, subject to the backend's retention rules; later operations that name $s$ fail.
        It completes when the reference is removed.
        Reclaiming unreferenced storage is often asynchronous or follows a retention policy, so \sys{} measures it separately, as the bytes freed and the time until they are freed.
 
  \item \texttt{exec($O$, $S$)} is a {\it data operation} that executes an ordered list $O$ of queries, transactions, data mutations, or schema and physical-design changes against the state references in $S$.
        With one reference in $S$, execution is branch-local.  If $S$ references multiple branches, queries reference tables qualified by the branch (e.g., \texttt{b1.orders}, \texttt{c4.orders}).  Branches may have divergent schemas, so a cross-branch query must explicitly map their schemas to be union-compatible before querying over them, much as in second-order queries like SchemaSQL~\cite{lakshmanan1996schemasql}.
        $S$ must only contain branches if there are write queries.  
        Transaction and write guarantees follow the backend's advertised semantics.  
\end{itemize}

\begin{table*}[t]
      \centering
      \small
      \setlength{\tabcolsep}{3pt}
      \newcommand{\mechrule}{\cmidrule[0.2pt](l){2-7}}
      \newcommand{\ty}[1]{\textit{(#1)}}
      \begin{tabular}{@{}>{\raggedright\arraybackslash}p{0.15\textwidth}
            >{\raggedright\arraybackslash}p{0.21\textwidth}
            >{\raggedright\arraybackslash}p{0.10\textwidth}
            >{\raggedright\arraybackslash}p{0.095\textwidth}
            >{\raggedright\arraybackslash}p{0.10\textwidth}
            >{\raggedright\arraybackslash}p{0.07\textwidth}
            >{\raggedright\arraybackslash}p{0.21\textwidth}@{}}
            \toprule
                           &                                 & \multicolumn{3}{c}{\textbf{Granularity}} &                                                    &                                                                          \\
            \cmidrule(lr){3-5}
            \textbf{Layer} & \textbf{Mechanism}              & \textbf{Branch}                          & \textbf{Copy}                                      & \textbf{Merge} & \textbf{Schema} & \textbf{Examples}                     \\
            \midrule
            Volume / filesystem
                           & Copy-on-write block volumes     & Server                                   & Storage block                                      & None           & Yes             & Xata, Tiger Data \ty{OLTP}            \\ \mechrule
                           & Filesystem reflinks             & Database                                 & Storage block                                      & None           & Yes             & PostgreSQL~18 reflink clone \ty{OLTP} \\ \mechrule
                           & Immutable snapshot layers       & Database                                 & Page                                               & None           & Yes             & MotherDuck \ty{OLAP}                  \\
            \midrule
            Page and log 
                           & Base images plus WAL            & Server                                   & Page                                               & None           & Yes             & Neon, Lakebase \ty{OLTP}              \\
            storage
                           &                                 & Database                                 & Segment & None           & Yes             & Turso \ty{OLTP}                       \\
            \midrule
            Storage engine
                           & Content-addressed (prolly) tree & Database                                 & Row group                                          & Cell (3-way)   & Yes             & Dolt, Doltgres \ty{OLTP}                        \\ \mechrule
                           & Immutable delta layers          & Database                                 & Field                                                & Field (3-way)   & Yes             & TerminusDB \ty{OLTP}                  \\ \mechrule
                           & Branch-aware MVCC               & Database                                 & Row                                                & App (3-way)    & ---             & TARDiS \ty{OLTP}                      \\
                           &                                 & Database                                 & Row                                                & None           & No              & TardisDB \ty{OLTP}                    \\
            \midrule
            Table / object metadata
                           & Native file manifests           & Table                                    & Row group                                          & Row (2-way)    & Partial         & SeekDB \ty{OLTP}                      \\
                           &                                 & Table                                    & Row group                                          & Row (3-way)    & Partial         & MatrixOne \ty{HTAP}                   \\
                           &                                 & Table                                    & Row group                                          & None           & Partial         & Snowflake \ty{OLAP}                   \\ \mechrule
                           & Versioned file references       & Repository                               & Object                                             & Object (3-way) & External        & lakeFS \ty{OLAP}                      \\
                           &                                 & Table                                    & Row group                                          & Fast-forward   & No              & Iceberg \ty{OLAP}                     \\
                           &                                 & Catalog                                  & Row group                                          & Table (3-way)  & Yes             & Bauplan \ty{OLAP}                     \\
            \midrule
            Query layer
                           & Record-list joins              & Table                                    & Row                                                & Row (2-way)           & Partial         & OrpheusDB \ty{bolt-on}                \\ \mechrule
                           & Interval-tagged rows            & Registered set                           & Row                                                & Row (3-way)    & Partial             & Chronos \ty{bolt-on}                  \\
            \bottomrule
      \end{tabular}
            \caption{Representative branching mechanisms. \textit{Branch}: smallest
                  branchable state;
                  \textit{Copy}: smallest copy-on-write unit; \textit{Merge}: integration granularity and method; 
                  \textit{Schema}: branch-local schema support. "---" indicates a schema-less data model.}
      \label{tab:taxonomy}
\end{table*}
\subsection{How is branching implemented?}
\label{sec:where-branching}

Systems implement branching at different layers of the stack, from external storage outside of the database engine, to various layers of database internals, to query rewriting in the user application. The choice affects branching efficiency and capabilities. Table~\ref{tab:taxonomy} summarizes 20
representative systems across each layer along four dimensions: granularity of branching, copy-on-write granularity, the granularity and method of merge, and whether a branch supports schema operations. We describe the differences in branching systems implemented at each layer.

\stitle{Volume and filesystem.}
Branching uses storage-level copy-on-write that is transparent to the engine.
Xata and Tiger Data fork PostgreSQL instances via copy-on-write block
volumes~\cite{xata-cow-2026,tiger-forks-2025}, PostgreSQL~18 clones a
database through filesystem reflinks~\cite{postgres18-createdatabase}, and
MotherDuck clones a DuckDB database by sharing its immutable storage
layers~\cite{motherduck-diffstorage}. A fork is a metadata operation, but the
smallest scope it can branch is a database or a server. The catalog is
branched with the data, so schema changes stay branch-local. However, the
storage sees blocks rather than rows, so it cannot tell which rows a branch
changed, let alone reconcile them by key. Thus none of these systems merges
branches on its own.

\stitle{Page and log storage.}
Branching is built into the storage that serves pages to the engine. Neon,
now the basis of Databricks' Lakebase, keeps base page images and the WAL
that follows them and rebuilds any page at any log position; a branch is a
new timeline forked at a chosen position that stores only the pages written
after it and reads the rest from its
parent~\cite{neon-pageserver,lakebase-branches}. Turso applies the idea to SQLite, sharing the parent's checkpointed file segments and WAL fragments until the branch's own writes are checkpointed into segments of its own~\cite{turso-cloud-storage}.
A branch is a metadata operation and, unlike volume copy-on-write, can start at
any point in the retained history. But a branch is usable only once its compute starts, reads pay to replay the log, and the parent's history up to each branch point must be kept as long as that branch lives. The storage still sees pages rather than rows, so none of these systems merges branches on its own.

\stitle{Storage engine.}
Here the engine's own data structures carry the versions, so it knows which
rows a branch changed. Dolt and Doltgres store tables as content-addressed
prolly trees: a write rewrites only the changed chunk and its ancestors up to the root, equal subtree hashes let a diff skip unchanged regions, and a three-way merge
reconciles data and schema~\cite{dolt-prolly,dolt-merges}. TerminusDB
stacks immutable deltas of document fields, schema included, and merges by
applying the diff since the common ancestor~\cite{terminusdb-branching}.
TARDiS and TardisDB instead make MVCC visibility branch-aware: TARDiS, a schema-less key-value store, keeps conflicting transactions as separate branches of the whole database state rather than resolving them per object, and leaves the merge to the
application~\cite{tardis2016}, while TardisDB adds
\texttt{CREATE BRANCH} to SQL over per-branch bitmaps but offers no merge
and no schema versioning~\cite{tardisdb2019}. Row-level history gives diff
and merge their meaning, but versioning the catalog with it is a separate
design choice.

\stitle{Table and object metadata.}
These systems keep data in immutable files and branch by giving the branch
its own metadata over the same files; writes add files, and the metadata
tracks which files each branch holds. SeekDB branches a table or database over shared SSTables; a branch may change its schema, but only allows it to merge into a table with the same one, via a two-way merge by primary key~\cite{seekdb-fork,seekdb-merge}. MatrixOne records lineage and merges three-way from the common ancestor, while tolerating only a small set of schema differences~\cite{matrixone-branching,matrixone-merge}. Snowflake clones tables, schemas, or databases over shared micro-partitions. A clone has its own schema, but permissions and ongoing ingestions do not come with it, and nothing merges back~\cite{snowflake-clone,snowflake-clone-considerations}.

Open formats move the metadata out of the engine: an Iceberg branch names a snapshot of one table, shares the table's schema, and merges only by
fast-forward~\cite{iceberg-branching}. lakeFS versions an object repository
and merges whole files, blind to rows and schemas~\cite{lakefs-branching};
Bauplan branches a catalog of Iceberg tables and detects conflicts per
table~\cite{bauplan-branches}. Since the unit of change is a file, a write
can rewrite far more data than the rows it changed.

\stitle{Query layer.}
Bolt-on systems leave the database engine as it is: they keep version
metadata in ordinary tables and rewrite queries so a branch sees only its
own rows. OrpheusDB versions a single relation by storing every record once
and keeping one list of records per version, so reading a version joins
that list with the record table. Its only merge is a checkout of several
versions, which unions their rows and keeps the first listed version's row
where primary keys match~\cite{orpheusdb}. Chronos tags each stored version of a row
with a visibility interval whose nesting encodes the branch tree, so a read
is a range predicate and a write splits an interval instead of copying
rows. A branch spans every registered table and file across stores,
and a merge compares both sides with their fork base per key and publishes
the result in one metadata transaction. A branch may change its schema,
copying a shared table's rows first, but with schema branching enabled the
native merge is refused. The branch exists only through this interface: a
query sent straight to the store sees every version at
once~\cite{chronos2026}.

\stitle{Implications for benchmark design.}
A benchmark for branching in agentic workloads should establish whether a system can run a representative workload, which operation or guarantee it lacks when it cannot, and where its time and storage go when it can.
The diversity in Table~\ref{tab:taxonomy} makes this difficult, because systems differ in what a branch contains, whether branches can merge at all, and where the cost of branching falls.
Even a shared operation name can hide different semantics: one system's merge is a two-way upsert, another's a three-way merge against a common ancestor.
The benchmark must therefore define one interface with precise semantics and map each system onto it, so that the same workload runs unchanged across systems and differences surface in the results as unsupported operations, failed correctness checks, or cost.
Developers building agentic applications can then choose a system by whether it runs their workload, and at what cost.

\section{Workloads and evaluation criteria}
\label{sec:workload}

\tikzset{
sp/.style={circle, draw=black, fill=black, inner sep=0pt, minimum size=4.2pt},
sd/.style={circle, draw=black, fill=white, inner sep=0pt, minimum size=4.2pt},
lf/.style={circle, draw=black, fill=black!35, inner sep=0pt, minimum size=4.2pt},
dc/.style={circle, draw=black!45, fill=white, inner sep=0pt, minimum size=4.2pt},
bs/.style={circle, draw=black, fill=black!35, inner sep=0pt, minimum size=6pt},
ln/.style={draw=black, line width=0.6pt},
hv/.style={draw=black, line width=1.5pt},
mg/.style={-{Stealth[length=4pt]}, draw=black, line width=0.6pt},
rb/.style={-{Stealth[length=4pt]}, draw=black, dashed, line width=0.6pt},
df/.style={draw=black!60, dotted, line width=0.8pt},
lb/.style={font=\scriptsize, inner sep=1pt},
xx/.style={font=\scriptsize\bfseries, inner sep=0pt},
}
\newcommand{\shapebox}{\useasboundingbox (-0.9,-3.4) rectangle (9.9,3.4);}

\begin{figure*}[t]
  \centering
  \begin{subfigure}[b]{0.32\textwidth}
    \centering
    \begin{tikzpicture}[x=0.5cm,y=0.5cm]
      \shapebox
      \node[bs,label={[lb]left:}] (r) at (0,0) {};
      \node[sd,label={[lb]below:$t_1$}] (t1) at (1.4,1.4) {};
      \node[sd,label={[lb]below:$t_T$}] (t2) at (1.4,-2.2) {};
      \draw[ln] (r)--(t1); \draw[ln] (r)--(t2);
      \node[lb] at (1.4,-0.6) {$\vdots$};
      \foreach \i in {1,...,4}{\node[sd] (a\i) at (1.4+0.9*\i,1.4) {};}
      \node[lf] (a5) at (1.4+0.9*5,1.4) {};
      \draw[ln] (t1)--(a1)--(a2)--(a3)--(a4)--(a5);
      \foreach \i in {1,...,4}{\node[sd] (b\i) at (1.4+0.9*\i,2.5) {};}
      \node[lf] (b5) at (1.4+0.9*5,2.5) {};
      \draw[ln] (t1)--(b1)--(b2)--(b3)--(b4)--(b5);
      \foreach \i in {1,...,2}{\node[sd] (c\i) at (1.4+0.9*2+0.9*\i,0.3) {};}
      \node[lf] (c3) at (1.4+0.9*5,0.3) {};
      \draw[ln] (a2)--(c1)--(c2)--(c3);
      \draw[df] (b5) -- (6.9,1.4); \draw[df] (a5) -- (6.9,1.4); \draw[df] (c3) -- (6.9,1.4);
      \node[lb,anchor=west] at (7.0,2.1) {$G$ leaves};
      \node[lb,anchor=west] at (7.0,1.4) {diff vs $t_1$};
      \node[lb,anchor=west] at (7.0,0.7) {$\times$ after scoring};
      \foreach \i in {1,...,4}{\node[sd] (d\i) at (1.4+0.9*\i,-2.2) {};}
      \node[lf] (d5) at (1.4+0.9*5,-2.2) {};
      \draw[ln] (t2)--(d1)--(d2)--(d3)--(d4)--(d5);
      \foreach \i in {1,...,3}{\node[sd] (e\i) at (1.4+0.9+0.9*\i,-1.1) {};}
      \node[lf] (e4) at (1.4+0.9*5,-1.1) {};
      \draw[ln] (d1)--(e1)--(e2)--(e3)--(e4);
      \node[sd] (f1) at (1.4+0.9*4,-3.3) {};
      \node[lf] (f2) at (1.4+0.9*5,-3.3) {};
      \draw[ln] (d3)--(f1)--(f2);
      \draw[df] (e4) -- (6.9,-2.2); \draw[df] (d5) -- (6.9,-2.2); \draw[df] (f2) -- (6.9,-2.2);
      \node[lb,anchor=west] at (7.0,-2.2) {diff vs $t_T$};
      \draw[ln,|-|,line width=0.4pt] (2.3,3.1) -- (5.9,3.1);
      \node[lb] at (4.1,3.35) {$S$ steps};
    \end{tikzpicture}
    \caption{\textbf{S1: agentic RL environment}}
  \end{subfigure}\hfill
  \begin{subfigure}[b]{0.32\textwidth}
    \centering
    \begin{tikzpicture}[x=0.5cm,y=0.5cm]
      \shapebox
      \node[bs,label={[lb]left:}] (m0) at (0,0) {};
      \node[sp] (m1) at (1,0) {};
      \node[sp] (m2) at (2,0) {};
      \draw[ln] (m0)--(m1)--(m2);
      \node[lb,anchor=north east] at (2.2,-0.3) {compaction};
      \node[sd,label={[lb]left:A}] (A) at (3.2,1.6) {};
      \node[sd,label={[lb]-60:B}] (B) at (3.2,0) {};
      \node[sd,label={[lb]left:C}] (C) at (3.2,-1.6) {};
      \draw[ln] (m2)--(A); \draw[ln] (m2)--(B); \draw[ln] (m2)--(C);
      \node[xx] at (3.9,-1.6) {$\times$};
      \node[lb,anchor=west] at (4.15,-1.6) {past retention period};
      \node[sp] (m3) at (4.4,0) {}; \node[sp] (m4) at (5.6,0) {};
      \node[sp,label={[lb]below:revert B}] (m5) at (6.8,0) {};
      \draw[ln] (B)--(m3)--(m4)--(m5);
      \node[lb] at (3.8,0.45) {ff};
      \draw[rb] (m5) to[out=100,in=-30] (3.7,1.25);
      \node[lb,anchor=west] at (6.9,0.9) {rebase onto A};
      \node[sp] (m3p) at (4.4,1.6) {}; \node[sp] (m4p) at (5.6,1.6) {};
      \draw[ln] (A)--(m3p)--(m4p);
      \node[sp] (m6) at (6.8,1.6) {}; \node[sp] (m7) at (8.0,1.6) {};
      \node[sp,label={[lb]above:head}] (m8) at (9.2,1.6) {};
      \draw[ln] (m4p)--(m6)--(m7)--(m8);
    \end{tikzpicture}
    \caption{\textbf{S2: agent context management}}
  \end{subfigure}\hfill
  \begin{subfigure}[b]{0.32\textwidth}
    \centering
    \begin{tikzpicture}[x=0.5cm,y=0.5cm]
      \shapebox
      \node[bs,label={[lb]left:}] (m0) at (0,0) {};
      \node[sp] (m1) at (1.2,0) {};
      \foreach \i in {2,...,7}{\node[sp] (m\i) at (1.2*\i,0) {};}
      \draw[ln] (m0)--(m1)--(m2)--(m3)--(m4)--(m5)--(m6)--(m7);
      \node[sd] (p1) at (2.4,2.4) {}; \node[sd] (p2) at (3.6,2.4) {};
      \draw[ln] (m1)--(p1)--(p2); \draw[mg] (p2)--(m4);
      \node[sd] (q1) at (2.6,1.2) {}; \node[sd] (q2) at (3.8,1.2) {}; \node[sd] (q3) at (5.0,1.2) {};
      \draw[ln] (m1)--(q1)--(q2)--(q3); \draw[mg] (q3)--(m5);
      \node[sd] (s1) at (2.4,-1.2) {};
      \draw[ln] (m1)--(s1); \draw[mg] (s1)--(m3);
      \node[sd] (u1) at (2.6,-2.4) {}; \node[sd] (u2) at (4.2,-2.4) {}; \node[sd] (u3) at (5.8,-2.4) {};
      \draw[ln] (m1)--(u1)--(u2)--(u3); \draw[mg] (u3)--(m6);
      \foreach \n in {m4,m5,m6}{\node[lb,anchor=south] at ($(\n)+(0.15,0.15)$) {!};}
      \node[lb,anchor=west] at (6.2,2.4) {$N$ agents};
      \node[lb,anchor=west] at (6.2,1.7) {$\times$ after merge};
      \node[lb] at (7.4,-1.0) {merge (conflicts)};
    \end{tikzpicture}
    \caption{\textbf{S3: multi-agent collaboration}}
  \end{subfigure}

  \vspace{1ex}
  \begin{subfigure}[b]{0.32\textwidth}
    \centering
    \begin{tikzpicture}[x=0.5cm,y=0.5cm]
      \shapebox
      \node[bs,label={[lb]left:}] (m0) at (0,0) {};
      \foreach \i in {1,...,9}{\node[sp] (m\i) at (\i,0) {};}
      \draw[hv] (m0)--(m9);
      \node[sd] (a1) at (1.5,1.8) {}; \node[sd] (a2) at (2.0,1.8) {};
      \node[sd] (a3) at (2.5,1.8) {}; \node[sd] (a4) at (3.0,1.8) {};
      \draw[ln] (m1)--(a1)--(a2)--(a3)--(a4);
      \draw[rb] (m3) -- (3.4,1.6);
      \node[sd] (a5) at (3.7,1.8) {};
      \node[lb,anchor=south] at ($(a5)+(0.15,0.15)$) {!};
      \node[sd] (a6) at (5.8,1.8) {}; \node[sd] (a7) at (7.6,1.8) {};
      \draw[ln] (a4)--(a5)--(a6)--(a7);
      \node[xx] at (8.3,1.8) {$\times$};
      \node[lb,anchor=west] at (3.7,0.9) {rebase};
      \draw[ln,|-|,line width=0.4pt] (1.3,2.8) -- (3.9,2.8);
      \node[lb] at (2.6,3.15) {dev phase};
      \draw[ln,|-|,line width=0.4pt] (5.5,2.8) -- (7.9,2.8);
      \node[lb] at (6.7,3.15) {review phase};
      \node[sd] (b1) at (5.5,-1.8) {}; \node[sd] (b2) at (6.0,-1.8) {};
      \node[sd] (b3) at (6.5,-1.8) {}; \node[sd] (b4) at (7.0,-1.8) {};
      \draw[ln] (m5)--(b1)--(b2)--(b3)--(b4);
      \draw[rb] (m7) -- (7.4,-1.6);
      \node[sd] (b5) at (7.7,-1.8) {};
      \node[lb,anchor=south] at ($(b5)+(0.15,0.15)$) {!};
      \node[sd] (b6) at (9.0,-1.8) {};
      \draw[ln] (b4)--(b5)--(b6);
      \node[xx] at (9.6,-1.8) {$\times$};
      \node[lb,anchor=west] at (-1.0,-1.0) {heavy production traffic};
    \end{tikzpicture}
    \caption{\textbf{S4: dev agent}}
  \end{subfigure}\hfill
  \begin{subfigure}[b]{0.32\textwidth}
    \centering
    \begin{tikzpicture}[x=0.5cm,y=0.5cm]
      \shapebox
      \node[bs,label={[lb]left:}] (m0) at (0,0) {};
      \foreach \i in {1,...,9}{\node[sp] (m\i) at (\i,0) {};}
      \draw[hv] (m0)--(m9);
      \node[lb,anchor=west] at (9.15,-0.5) {head};
      \node[lb,anchor=west] at (9.15,0.5) {incident};
      \node[sd] (i1) at (5.3,2.2) {}; \draw[ln] (m5)--(i1); \node[xx] at (5.3,2.9) {$\times$};
      \node[sd] (i2) at (6.3,2.2) {}; \draw[ln] (m6)--(i2); \node[xx] at (6.3,2.9) {$\times$};
      \node[sd] (i3) at (7.3,2.2) {}; \draw[ln] (m7)--(i3); \node[xx] at (7.3,2.9) {$\times$};
      \draw[df] (i1) -- (m9); \draw[df] (i2) -- (m9); \draw[df] (i3) -- (m9);
      \draw[rb] (m9) to[out=-70,in=-70,looseness=1.1] (m6);
      \node[lb] at (7.5,-2.4) {reset};
      \node[lb] at (2.4,-0.8) {heavy production traffic};
    \end{tikzpicture}
    \caption{\textbf{S5: ops agent}}
  \end{subfigure}\hfill
  \begin{subfigure}[b]{0.32\textwidth}
    \centering
    \begin{tikzpicture}[x=0.5cm,y=0.5cm]
      \shapebox
      \node[bs,label={[lb]left:}] (m0) at (0,0) {};
      \foreach \i in {1,...,7}{\node[sp] (m\i) at (1.25*\i,0) {};}
      \draw[hv] (m0)--(m7);
      \node[sd] (a1) at (2.0,1.9) {}; \node[sd] (a2) at (3.0,1.9) {};
      \node[sd] (a3) at (3.6,2.9) {};
      \node[sd] (a4) at (4.0,1.9) {}; \node[sd] (a5) at (5.0,1.9) {};
      \draw[hv] (m1)--(a1)--(a2)--(a4)--(a5);
      \draw[ln,draw=black!45] (a2)--(a3);
      \draw[rb] (a3) to[out=200,in=80] (a2);
      \node[lb,anchor=west] at (3.9,2.9) {reset};
      \draw[rb] (m4) -- (5.6,1.7);
      \node[lb,anchor=east] at (5.2,1.0) {rebase};
      \node[sd] (a6) at (6.0,1.9) {};
      \draw[hv] (a5)--(a6);
      \draw[mg] (a6)--(m6);
      \node[sd] (b1) at (5.5,-1.9) {}; \node[sd] (b2) at (6.4,-1.9) {}; \node[sd] (b3) at (7.2,-1.9) {};
      \draw[hv] (m4)--(b1)--(b2)--(b3);
      \draw[rb] (m6) -- (7.7,-1.7);
      \node[sd] (b4) at (8.0,-1.9) {};
      \draw[hv] (b3)--(b4);
      \draw[mg] (b4)--(m7);
      \node[lb,anchor=west,align=left] at (-1.0,-1.0) {heavy analytical traffic\\with occasional writes};
      \node[lb,anchor=west] at (0.3,-2.6) {high-volume writes, $\times$ after merge};
    \end{tikzpicture}
    \caption{\textbf{S6: data agent}}
  \end{subfigure}

  \vspace{0.5ex}
  {\scriptsize\setlength{\tabcolsep}{0pt}
    \begin{tabular}{c}
      \tikz[baseline=-0.6ex]\node[bs]{}; starting state\quad
      \tikz[baseline=-0.6ex]\node[sp]{}; main commit\quad
      \tikz[baseline=-0.6ex]\node[sd]{}; side-branch commit\quad
      \tikz[baseline=-0.6ex]\node[lf]{}; final state read across branches\quad
      \tikz[baseline=-0.6ex]\draw[mg] (0,0)--(0.5,0); merge\quad
      \tikz[baseline=-0.6ex]\draw[rb] (0,0)--(0.5,0); rebase or reset\quad
      \tikz[baseline=-0.6ex]\draw[df] (0,0)--(0.5,0); diff\quad
      ! conflict\quad
      $\times$ deleted
    \end{tabular}\par}
  \caption{Example branch shapes for the six scenarios. Each panel shows a
    small instance of the scenario's branch history; the driver settings in
    Table \ref{tab:config} control its scale. Thick edges mark heavy read or
    write traffic.}
  \label{fig:shapes}
\end{figure*}
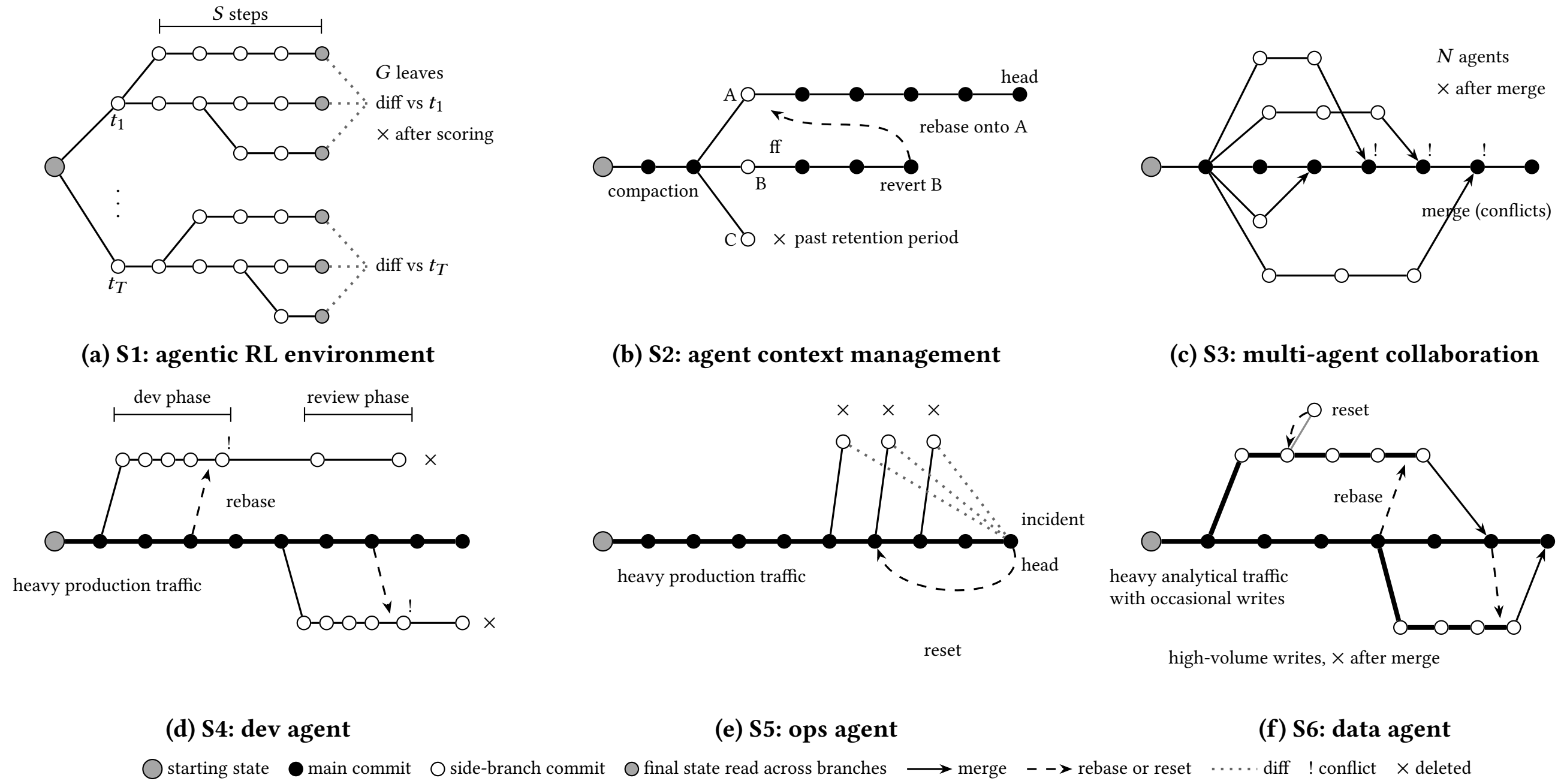
With the common operations defined (\S\ref{sec:branch-operations}), we now specify the scenarios that
exercise them and the metrics to collect. We first present six agent scenarios that motivate branching. For each, we describe the required branch operations and the type and volume of data work.
Then we identify the metrics an end user running these scenarios would care about.
\providecommand{\cmark}{\ding{51}}
\begin{table}[t]
  \centering
  \caption{Branching operations each scenario issues. A checkmark means the scenario uses the operation.}
  \label{tab:verbs-by-scenario}
  \small
  \setlength{\tabcolsep}{5pt}
  \begin{tabular}{lcccccccc}
    \toprule
       & branch & commit & diff   & merge  & rebase & revert & reset  & delete \\
    \midrule
    S1 & \cmark & \cmark & \cmark &        &        &        &        & \cmark \\
    S2 & \cmark & \cmark &        & \cmark & \cmark & \cmark &        & \cmark \\
    S3 & \cmark & \cmark &        & \cmark &        &        &        & \cmark \\
    S4 & \cmark & \cmark &        &        & \cmark &        &        & \cmark \\
    S5 & \cmark & \cmark & \cmark &        &        &        & \cmark & \cmark \\
    S6 & \cmark & \cmark &        & \cmark & \cmark &        & \cmark & \cmark \\
    \bottomrule
  \end{tabular}
\end{table}

\subsection{Six scenarios}
\label{sec:workload:workflows}

Our six scenarios follow an online retailer's agentic development
from training (S1), through context and multi-agent state management
(S2--S3), to development, incident recovery, and warehouse maintenance (S4--S6).
We use the CH-benCHmark~\cite{cole2011mixed} database, which combines TPC-C’s order-entry tables with TPC-H’s analytical queries, and extend each scenario with a few tables for its agents’ state. We synthesize data under this schema at scale factor $W$ (the number of TPC-C warehouses, which sets the base table sizes), and scale branch operations and data operations independently with branch and data intensity multipliers. Appendix~\ref{app:schema} gives the extended schemas for each scenario. We describe each scenario's implementation, as well as how they are configured and how they scale in Section~\ref{sec:benchmark}.

Each scenario stresses different aspects of the branch lifecycle. Figure~\ref{fig:shapes} illustrates each scenario's branching patterns, while
Table~\ref{tab:verbs-by-scenario} summarizes the branch operations they exercise.




\stitle{S1: Agentic RL environment.}
This scenario stresses bursty branch creation and deletion, and isolation across
large numbers of related branches. The retailer trains an operations agent
using Group Relative Policy Optimization (GRPO)~\cite{deepseekmath} to repair
database errors (e.g., inconsistent inventory). It generates $T$ tasks,
each in a separate branch, and initializes the branch with injected errors.
The agent in each branch executes tree-based exploration~\cite{ji2025treesearchllmagent}
to generate $G$ rollouts, each with a total of $S$ steps from root $t_i$ to
the leaf. Each task then computes diffs between its $G$ leaves and the initial
state $t_i$, and performs a cross-branch query across all $G$ leaves within
its group to compute GRPO rewards. The task's branches are then deleted.

\stitle{S2: Agent context management.}
This scenario stresses history manipulation and branch retention with modest
data volumes. For long-running agents, they periodically run compaction when the
context exceeds the finite context-window~\cite{packer2024memgptllmsoperatingsystems,lin2026scroll}. Context summarization and curation
increasingly rely on DBMSs and can be modeled as schema creation/evolution,
view and index creation, aggregations over history, deduplication, and data curation~\cite{chhikara2025mem0,xu2025amem,fang2026lightmem}, where
poor choices can severely degrade task outcomes~\cite{zhang2026agentic,anthropic2025context}.
At the start of compaction, the agent forks $N$ branches (e.g., $A$, $B$, and $C$) to try
alternative strategies. The agent commits each branch and compares them to
tentatively select $B$, and fast-forwards (\texttt{ff}) into main. If later
evaluations suggest it was a poor strategy, the agent reverts $B$ and rebases
the later interactions onto branch $A$.

\stitle{S3: Multi-agent collaboration.}
This scenario stresses frequent merge conflicts and history access for conflict
resolution. Motivated by multi-agent systems like Beads and Gastown~\cite{yegge2025beads},
$N$ agents manage tasks, assignments, and other shared state. Over $R$ rounds,
agents branch from a common checkpoint and perform small batches of reads and
writes, with row updates overlapping on $K$ keys, and wait for all agents to
merge with main. The main branch runs concurrent reads, creates commits, and updates at rate $\lambda$.
Agents merge into main individually. To reconcile conflicts (\texttt{!}), each
agent reviews the conflicting histories and chooses a resolution strategy.
Agent branches are deleted post-merge.

\stitle{S4: Agentic development.}
This scenario stresses long-lived branches, schema edits, and rebase under divergence~\cite{xata-coding-agent,replit-migrations}.
Agents create $N$ feature branches, with $M$ concurrent at a time: each branch
makes many schema and data changes during development, periodically rebases
to main (whose schema and data evolve concurrently), then enters a quieter
review phase with occasional modifications. The main branch is constantly under heavy 
production traffic, which may result in a rebase conflict for the dev branch. 
After review, code changes and schema migrations are deployed to production, and development branches are
deleted~\cite{neon-preview-environments}.

\stitle{S5: Operations agent.}
This scenario stresses historical access and point-in-time recovery under production load.
The workload generates a dense history of $H$ main commits and places a
corrupting deployment $F$ commits before the head. An operations agent
investigates when corruption began and identifies a recovery point~\cite{chen2025aiopslab}.
It creates $B$ investigation branches from historical commits within the most
recent $W_h$ commits. Each branch runs diagnostic queries and calls \texttt{diff()}
to compare its historical state with the current head~\cite{neon-incident-recovery}.
Production traffic optionally continues throughout the investigation, exercising
historical reads alongside ongoing writes. After finding a valid recovery point,
the agent hard-resets main to that commit and deletes the branches.


\stitle{S6: Data agent.}
This scenario stresses storage amplification, rebase and merge into an evolving
warehouse, and reclamation. Data pipeline agents ingest $B$ batches of $M$ order
rows each, with up to $C$ concurrent batches, while analysts run heavy
analytical queries on the main branch of the retailer's warehouse~\cite{snowflake-agentic-etl,jin2025eltbenchendtoendbenchmarkevaluating}.
Each batch branches from the latest commit on main~\cite{bauplan-agentic-data,obrien2026writeaccess},
updates base and derived tables over $S$ execution steps, periodically commits
completed updates, and reads data for verification.
Every ingestion pipeline may fail $T$ validations, then resume after resetting to an earlier commit. Completed batches are rebased onto the latest warehouse state,
conflicts are resolved, and the batches are merged. Their branches are then deleted.

\begin{table*}[t]
  \centering
  \caption{Benchmark scenario configuration (defaults of $W$=1, data and branch intensities = 1)}
  \label{tab:config}
  \small
  \setlength{\tabcolsep}{5pt}
  \begin{tabular}{lr>{\raggedright\arraybackslash}p{3.4cm}>{\raggedright\arraybackslash}p{7.2cm}r}
    \toprule
                   & Agent   & Branch work                                                                           & Data work                                                                                                                                                                                          & Spine   \\
                   & workers & (scale with branch intensity)                                                        & (scale with data intensity)                                                                                                                                                                       & workers \\
    \midrule
    S1 RL env\    & 16      & 16 tasks $\times$ 16 rollouts (one branch each)                                       & Per rollout: 30 exec() steps; per step: 4 reads + 4 writes + 10\% probability of schema change                                                                                         & --      \\
    \midrule
    S2 Context     & 3       & 8 compaction cycles $\times$ 3 candidate branches; 1 $\times$ (merge, revert, rebase) & Per cycle: 100 exec() on spine (1 write + 1 read each), 50\% probability of index/view creation on a candidate branch                                                                              & --      \\
    \midrule
    S3 Multi-agent & 16      & 4 rounds $\times$ 128 agent branches (1 merge each)                                   & Per round: 1 exec() on each agent branch (5 writes + 3 reads, 30\% of edits on shared keys), 200 spine exec() (1 write each)                                                                       & --      \\
    \midrule
    S4 Dev agent   & 4       & 24 dev branches (2 rebases each)                                                       & Per dev branch: 30 dev exec() (1 with 4 DDL, 29 with 5 writes and 1 read); 150 review steps, each with a 10\% chance of an exec() (1 write + 1 read) or a 0.5 s sleep. Spine: one commit every 200 txns & 8       \\
    \midrule
    S5 Ops agent   & 4       & 8 investigation branches (1 diff + 1 commit on each); 1 reset                         & Per branch: 1 exec() (10 reads and 10 writes). Spine: a commit every 20 TPC-C txns, 500 commits + 1 injected schema corruption 40 commits before HEAD per incident.                                & 8       \\
    \midrule
    S6 Data agent  & 8       & 32 batch branches (1 reset, 1 rebase, 1 merge each)                                   & Per batch: 10 exec() steps (1500 writes + 500 reads each). Spine: CH-benCHmark load at analytical fraction 80\%                                                                                    & 4       \\
    \bottomrule
  \end{tabular}
\end{table*}

\subsection{Metrics of interest}
\label{sec:workload:properties}


An end user cares about whether a system runs their workloads correctly and efficiently. Thus, each run records the status of every API call (\texttt{ok}, \texttt{failed}, or \texttt{unsupported}), timeout details, and the outcome of every invariant check, along with the run's wall-clock elapsed time and the latency of each branch and data operation.

\stitle{Correctness.} A workflow is correct if it finishes, every branch operation is supported and completes, and the branches hold the expected state. A challenge is that the system may execute every operation yet allow data to leak into a sibling branch, drop rows during a merge or rebase, miss schema changes in a diff or reset, or introduce other semantic errors. Thus, we check correctness invariants after each branch operation throughout execution (Appendix~\ref{app:checks}).

\stitle{Performance.} We measure end-to-end performance using wall-clock elapsed time, including interference from the traffic that S3--S6 run concurrently on main. We report worker time separately for branch and data operations to understand where the costs lie.

\section{Benchmark construction}
\label{sec:benchmark}

\begin{figure}[t]
  \centering
  \iflatexml
    \includegraphics[width=6.85cm]{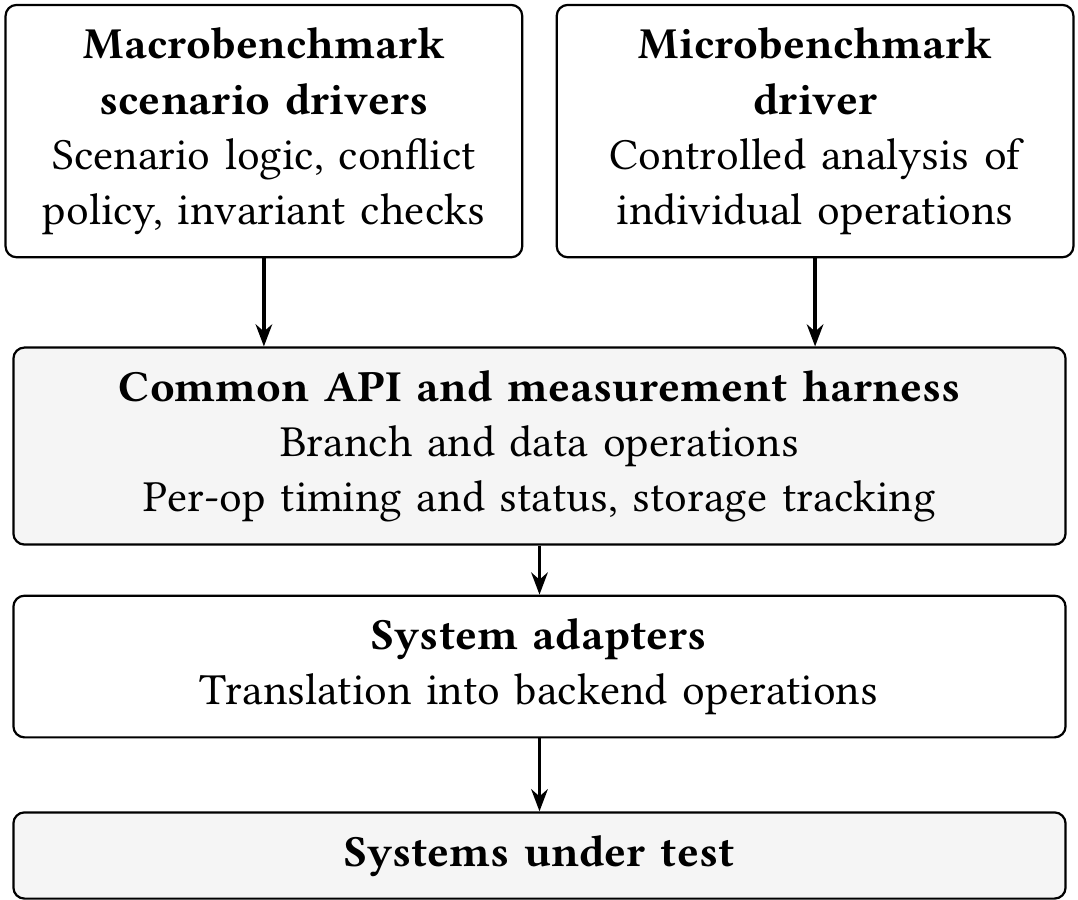}
  \else
  \begin{tikzpicture}[
    box/.style={draw, rounded corners=2pt, align=center,
        text width=6.4cm, minimum height=0.5cm, inner sep=4pt,
        font=\small},
    half/.style={box, text width=3.0cm},
    arr/.style={-{Stealth[length=4pt]}, line width=0.6pt}]
    \node[half] (drivers) at (-1.75,4.6) {\textbf{Macrobenchmark \\scenario drivers}\\
      Scenario logic, conflict policy, invariant checks};
    \node[half] (micro) at (1.75,4.6) {\textbf{Microbenchmark driver}\\
      Controlled analysis of individual operations};
    \node[box,fill=black!4] (api) at (0,2.6) {\textbf{Common API and measurement harness}\\
      Branch and data operations\\
      Per-op timing and status, storage tracking};
    \node[box] (adapters) at (0,1.2) {\textbf{System adapters}\\
      Translation into backend operations};
    \node[box,fill=black!4] (systems) at (0,0) {\textbf{Systems under test}};
    \draw[arr] (drivers.south) -- (drivers.south |- api.north);
    \draw[arr] (micro.south) -- (micro.south |- api.north);
    \draw[arr] (api.south) -- (adapters.north);
    \draw[arr] (adapters.south) -- (systems.north);
  \end{tikzpicture}
  \fi
  \caption{\sys architecture. The macrobenchmark scenario
    drivers and the microbenchmark driver share a common API and
    measurement harness.}
  \label{fig:benchmark-architecture}
\end{figure}
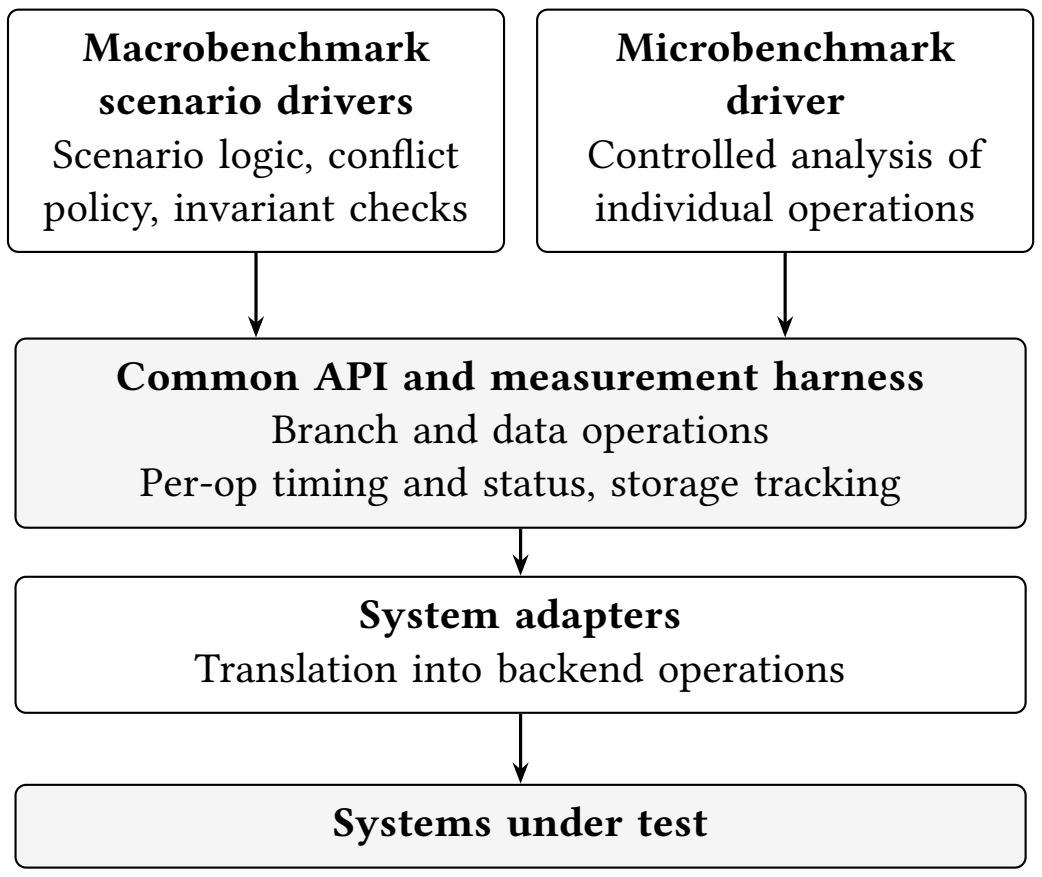

\sys implements the six scenarios as separate
driver scripts on top of the common API. A per-system adapter translates the calls into system-specific operations.
Figure~\ref{fig:benchmark-architecture} shows these layers and the systems
under test. Table~\ref{tab:config} demonstrates how workers, branch operations, and data operations are configured for each scenario. 

\subsection{Macrobenchmark scenario drivers}
\label{sec:benchmark:drivers}

Each driver implements one scenario by issuing branch and data operations
through the common API.
It starts agent workers, coordinates concurrent branch activity,
issues scenario-specific background workloads,
and determines when to reset, rebase, merge, or delete branches. Its configuration separates three axes that can be tuned independently: the data scale sets how large the database is, the branch intensity sets how many branch operations the scenario issues, and the data intensity sets how much SQL runs on each branch. The two intensities are multipliers over the scenario's explicit parameters, so branching work and ordinary data work can be scaled separately.

\stitle{Execution setup.}
A run first seeds the database, starts the scenario's background data load, and then executes the scenario's work using a thread pool of agent workers. Each worker has its own backend connection and random seed for reproducibility. Branch workloads use the common operations (\S\ref{sec:branch-operations}), while data workloads vary by scenario. Table~\ref{tab:config} summarizes the data workload, and Appendix~\ref{app:schema} lists the statements issued by each scenario's \texttt{exec()} calls. 
Each API call logs its operation latency, status, and any errors to a Parquet
file as well as the run's JSON summary. A run has a wall-clock budget, while an individual operation has a timeout beyond which it is canceled to avoid blocking the run and recorded as \texttt{failed}, with timeout details. Seed-data setup is neither timed nor reported. 

\stitle{Conflict policies and invariant checks.}
In order for conflicts to be handled deterministically, each scenario either uses a rule that defaults to a winner or exposes a resolver callback to apply scenario-specific logic to
the conflicting rows. In this way, differences in merge results reflect a backend's semantics rather than the scenario.

With the exception of data operations within a single branch, every operation may potentially deviate from the expected semantics as defined by the common API. For these operations, we design invariant checks that ensure the operation's resulting database state is correct. The first failed invariant check is logged and stops the run immediately. We report failures from subtle semantic differences in Section~\ref{sec:eval:rq1}. While each scenario does not check every operation type, the six scenarios together cover all branch operation types. Appendix \ref{app:checks} lists each scenario's checks.


\begin{table}
  \centering
  \caption{Common API support by system. N is native; S is simulated by the adapter (mechanism in parentheses).
    LR: LSN read, SC: SCN read, SR: snapshot read, CR: checkpoint read,
    DC: DB clone, FT: foreign table, DD: DB drop.
    \texttt{diff} is over rows and schema. $^\dagger$: the engine has a primitive
    for the operation but its semantics differ from those specified by the API.}
  \label{tab:native}
  \footnotesize
  \setlength{\tabcolsep}{2pt}
  \begin{tabular}{@{}rcccccc@{}}
           & \textbf{Neon} & \textbf{Dolt/Doltgres} & \textbf{SeekDB} & \textbf{MatrixOne} & \textbf{Chronos} & \textbf{file\_copy} \\
    branch & N      & N & N                 & N                 & N                 & S (DC) \\
    commit & N      & N & N                 & N                 & N                 & S (DC) \\
    diff   & S (LR) & N & S (SC)$^\dagger$  & S (SR)$^\dagger$  & S (CR)$^\dagger$  & S (FT) \\
    merge  & S (LR) & N & S (SC)$^\dagger$  & S (SR)$^\dagger$  & S (CR)$^\dagger$  & S (FT) \\
    rebase & S (LR) & N & S (SC)            & S (SR)            & S (CR)            & S (DC) \\
    revert & S (LR) & N & S (SC)            & S (SR)            & S (CR)            & S (FT) \\
    reset  & N      & N & S (SC)            & S (SR)$^\dagger$  & S (CR)            & S (DC) \\
    delete & N      & N & N                 & N                 & N                 & S (DD) \\
  \end{tabular}
\end{table}

\subsection{Microbenchmark driver}
\label{sec:benchmark:micro}

In contrast to the macrobenchmark scenarios, which interleave contending operations, the microbenchmarks evaluate individual branch and data operations.  
An experiment's untimed setup builds a branch history of a specified size and shape, and populates branches with seed data. After a warmup, the timed phase issues $N$ calls of a single operation type: single-threaded for latency or across threads for throughput.  Since the macro- and microbenchmarks use the common API, their results are directly comparable.    

\subsection{Common API and measurement}
\label{sec:benchmark:interface}
\label{sec:benchmark:measurement}
\stitle{Common API.}
We use the common API defined in \Cref{sec:branch-operations}, and adapt each system to implement these operations.  
Each operation may be {\it natively} supported, require the adapter to compose backend operations or manage state outside the backend, or be {\it unsupported} if not expressible.   If a run encounters an unsupported operation, the operation is logged and the run stops immediately. The scenario is reported as unsupported.

\stitle{Measurement.} 
Each API call records its ID, operation latency, and status (\texttt{ok}, \texttt{failed}, or \texttt{unsupported}), with error and timeout details recorded separately.  Tracking at the API level ensures that latency includes all adapter-specific work (e.g., retries, complex logic, resource acquisition).  
Each run reports whether it completed, timed out, or stopped early and why, together with workflow support, counts of each API call status, and the set of unsupported operations encountered. It also reports counts of invariant checks that passed or failed.

Storage is measured at fixed intervals during the
run and at three points at the end of a scenario: upon scenario completion, after the engine's
garbage collection if that is exposed, and after the run's branches are deleted. Some backends support per-operation storage deltas; they can be optionally enabled since their cost can be non-trivial.

\subsection{Evaluated systems and adapters}
\label{sec:benchmark:adapters}

We study seven systems described in \Cref{sec:where-branching} that collectively cover all five implementation layers: PostgreSQL 18's file\_copy, Neon, Doltgres, Dolt, SeekDB, MatrixOne, and Chronos.
 
An adapter is designed for each system so its functionality meets the common API's signature and semantics.   
An operation is \emph{native} when the system holds the versioned state and performs the operation with our specified semantics (\S\ref{sec:branch-operations}), while the adapter only issues the system’s command or API call and records a handle to the result, such as a branch id or a snapshot name.
It is \emph{simulated} when the system has no such operation, or has one whose semantics differ. The adapter then supplies the logic but never the state: it reads each input state through the system's own versioned read, snapshot or clone, computes the differences itself, applies the outcome with ordinary SQL, and records the lineage and schema the system does not keep, but it never copies rows. A simulated operation is therefore only as correct as the data the system can return, so it isolates what the system's versioned state can express, with the operations' logic held fixed across systems.

Table~\ref{tab:native} summarizes operation support across the systems. Lifecycle operations (branch, commit, and delete) are native on all six systems with native branching support, while few support comparison and reconciliation operations (diff, merge, reset).  Simulating the latter class requires reading the two reconciled branches, which  systems implement differently: SeekDB uses a flashback read at an
SCN (SC); Neon creates a branch at an LSN (LR); Chronos uses its own diff; and PostgreSQL uses a cloned database (DC) or a foreign table (FT).

In some cases, the system's native primitive is named similarly but doesn't preserve our expected semantics:
\begin{itemize}
  \item \emph{SeekDB.} \texttt{MERGE TABLE} performs a two-way rather than a three-way merge, while \texttt{DIFF TABLE} misses schema differences.  
  \item \emph{MatrixOne.}   Its native \texttt{diff} and \texttt{merge} find the common ancestor to compare/merge row changes (but not schema changes). They fail when column types differ or when a column has been dropped and recreated. Merge omits source columns not in the target. 
  \item \emph{Chronos.} \texttt{diff} only supports rows and compares commit history rather than state: a key inserted and later removed is marked modified even though it is absent in the before and after states. Its \texttt{merge\_apply} also fails if schema branching is enabled.  
\end{itemize}
\noindent Rather than mark the operation as unsupported, we simulate the API with best-effort application-side changes.  We then run each scenario in native-only mode and with simulation enabled.

\stitle{Simulated operations} use the following algorithms.  Each engine specializes how branches and commits are read.
\begin{itemize}
  \item \texttt{Data diff}: 
  Only shared columns within a table are compared, and a table only on one side is reported as all of its rows added or deleted.   If the two states are in different databases or on different computes (file\_copy, Neon), each side hashes its rows per key bucket and differing buckets are transferred and compared. On the same server (SeekDB), the two reads are anti-joined on the key. 
  MatrixOne and Chronos use the engine's diff for the rows. 
  
  \item \texttt{Schema diff} reports new/deleted tables, and columns added/dropped/edited for shared tables.  Dolt names the tables whose schema differs natively; column detail, and the whole diff elsewhere, comes from the catalog read at each state. SeekDB, MatrixOne and Chronos keep no per-commit catalog the adapter can query, so the adapter records a schema fingerprint with each commit and uses it for commit refs.
  
  \item \texttt{Three-way merge} uses the branching point as the base of comparison.   Schemas are reconciled additively: tables and columns only on one side are created on the other, and a column with different types on the two sides is a schema conflict.   Data changes on each side are compared with the base by key using anti-joins; if a row's values changed on both sides, it is a conflict.  Conflicts are resolved by the scenario's policy.  For MatrixOne, the adapter handles schema merge, while the system handles data merge.  
  

  \item \texttt{Rebase.} The adapter merges upstream changes into the branch using a three-way merge, then records the upstream's head as the branch's new base. Subsequent rebases consider only newer upstream changes.\footnote{MatrixOne's diff can omit updates and deletions when comparing a branch with an upstream version other than the branch point or current head. It also provides no primitive to change an existing branch's base. Its adapter therefore creates a new branch from the upstream's head, then reads the original branch's changes from a snapshot and applies them to the new branch.}

  \item \texttt{Revert} diffs a commit against its predecessor, applies the inverse changes to the current head, and commits the result. 
  \item \texttt{Reset} uses time-travel reads where
  the adapter restores the target commit's recorded schema, then diffs the head against the commit's snapshot
  and applies the row changes needed to match that snapshot. file\_copy instead replaces the branch database with a clone of the target commit’s snapshot.
  
\end{itemize}

\stitle{Attempted Systems.}
We also tried running several other systems. Bauplan and MotherDuck are both are built for OLAP-style batch ingestion rather than the many small row-level reads/writes our OLTP/HTAP-style scenarios issue, so a single agent step took tens of seconds on them and full-scale runs were impractical. Xata's  storage overhead was too high to finish running any workflow on a local machine. On Snowflake, our account was banned shortly after starting experiments. So we exclude these from the comparison

\section{Evaluation}
\label{sec:evaluation}

We now study three research questions.
\textbf{RQ1:} Can systems correctly execute the scenarios? 
\textbf{RQ2:} What are the latency and storage costs for branching operations, and how do they scale?
\textbf{RQ3:} How do the systems perform on the scenarios end to end?

\subsection{Experimental setup}
\label{sec:eval:setup}

\stitle{Systems and environment.}
We evaluate all seven systems in Section~\ref{sec:benchmark:adapters}.
All but Neon run as a single server on a c8i.4xlarge EC2 instance
(16 vCPUs, 32 GB RAM) with a 500 GB EBS volume in us-east-1, built from source or
installed from release binaries. Neon is reached through its public API with a
hosted service also in us-east-1.
The driver runs on a separate, identical instance, under Linux 7.0 and Python 3.13, and reaches the backend over the network, so every operation, like an application, incurs a network round trip. 
Detailed versions, deployments and settings changed from each system's defaults can be found in Appendix~\ref{a:eval:setup}.

\stitle{Workloads and configuration.}
We run the experiments with CH-benCHmark data at scale factor $W=1$, with branch and data operations (listed in Table~\ref{tab:config}) at intensity 1. We run each scenario twice: once using only native operations and once with the adapter's simulated operations when needed (Section~\ref{sec:benchmark:adapters}).


\subsection{RQ1: Do the scenarios finish correctly?}
\label{sec:eval:rq1}

\providecommand{\cmark}{\ding{51}}
\providecommand{\xmark}{\ding{55}}
\begin{table}[t]
  \centering
  \renewcommand{\cmark}{\textcolor{green!45!black}{\ding{51}}}
  \renewcommand{\xmark}{\textcolor{red!75!black}{\ding{55}}}
  \caption{Do the scenarios finish correctly? Each pair reports results
    with (native only / simulation enabled). \\\cmark: completed and passed every
    invariant check; \xmark: stopped after a failed invariant check or at an
    unsupported operation.}
  \label{tab:rq1-outcomes}
  \small
  \setlength{\tabcolsep}{3pt}
  \begin{tabular*}{\columnwidth}{@{\extracolsep{\fill}}rcccccc@{}}
    & \textbf{S1}                & \textbf{S2}                & \textbf{S3}                & \textbf{S4}                & \textbf{S5}                & \textbf{S6}                \\
    \midrule
    Dolt       & \cmark\,/\,\cmark & \cmark\,/\,\cmark & \cmark\,/\,\cmark & \cmark\,/\,\cmark & \cmark\,/\,\cmark & \cmark\,/\,\cmark \\
    Doltgres   & \cmark\,/\,\cmark & \cmark\,/\,\cmark & \cmark\,/\,\cmark & \cmark\,/\,\cmark & \cmark\,/\,\cmark & \xmark\,/\,\xmark \\
    Chronos    & \xmark\,/\,\cmark & \xmark\,/\,\cmark & \xmark\,/\,\cmark & \xmark\,/\,\cmark & \xmark\,/\,\cmark & \xmark\,/\,\xmark \\
    MatrixOne  & \xmark\,/\,\cmark & \xmark\,/\,\cmark & \cmark\,/\,\cmark & \xmark\,/\,\cmark & \xmark\,/\,\cmark & \xmark\,/\,\cmark \\
    SeekDB     & \xmark\,/\,\cmark & \xmark\,/\,\cmark & \xmark\,/\,\cmark & \xmark\,/\,\cmark & \xmark\,/\,\xmark & \xmark\,/\,\cmark \\
    Neon       & \xmark\,/\,\cmark & \xmark\,/\,\cmark & \xmark\,/\,\cmark & \xmark\,/\,\cmark & \xmark\,/\,\cmark & \xmark\,/\,\cmark \\
    file\_copy & \xmark\,/\,\cmark & \xmark\,/\,\cmark & \xmark\,/\,\cmark & \xmark\,/\,\cmark & \xmark\,/\,\cmark & \xmark\,/\,\cmark \\
  \end{tabular*}
\end{table}

Table~\ref{tab:rq1-outcomes} shows the results of whether scenarios finish correctly. A scenario run is correct if it completes, reports no operation as unsupported, and passes every invariant check.  We first analyze execution when using native operations only, and then with simulated operations.  

\stitle{Native operations only.} Only Dolt finished all six scenarios correctly. Other systems fail either due to unsupported native operations, or bugs and semantic differences triggering invariant checks.
\begin{itemize}
  \item \emph{Dolt} and \emph{Doltgres} provide every branch operation the scenarios use, so their native runs and simulated runs are the same. Dolt completes all six scenarios. Doltgres fails S6 because a type-casting bug in version 1.4.0 produces an incorrect row count, causing a reset invariant check to fail. 
  \item \emph{Chronos} failed on every scenario due to the lack of native rebase
        (S2, S4, S6), revert (S2), and reset (S5, S6). Its native diff missed schema differences (S1) and compares version histories rather than states (S5), and it rejects all merges once schema branching is enabled (S2, S3, S6).
  \item \emph{MatrixOne} completes only S3. Its other scenarios fail because it lacks native revert (S2) and rebase (S2, S4, S6). diff misses schema differences (S1), and \texttt{RESTORE DATABASE} used for reset doesn't preserve history before the reset point and fails invariant checks (S5). 
  \item \emph{SeekDB} failed every scenario due to lack of native revert (S2), rebase (S2, S4, S6) and reset (S5, S6). diff misses schema differences (S1), and its two-way merge discards a side rather than reconciling them, which failed an invariant (S3).
  \item \emph{Neon} failed every scenario due to lack of native
        diff (S1, S5), merge (S2, S3, S6), rebase (S2, S4, S6) and revert
        (S2).
  \item \emph{file\_copy} has no native branching primitives.
\end{itemize}

\stitle{Simulated operations.}
Dolt, Neon, MatrixOne, and  file\_copy are now able to finish every scenario. Other system failures reveal system limitations:
\begin{itemize}
  \item \emph{Doltgres} fails S6 for the exact same type-casting bug.
  \item \emph{Chronos} fails S6 (and occasionally S1) because of an engine defect in its interval table: a versioning write can violate the table's primary key, failing the statement and leaving rows missing. 
  
  \item \emph{SeekDB} failed S5 because it only versions rows and not the schema. If column $C$ is dropped, reads of states preceding the drop omit $C$, failing the invariant check that expects the column.
  
 \end{itemize}


\begin{figure*}[t]
\centering
\includegraphics[width=\textwidth]{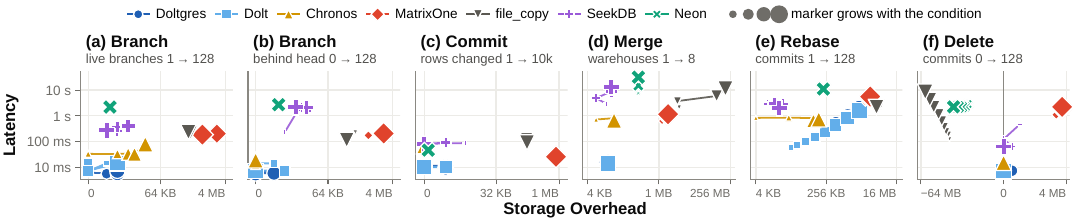}
\caption{Cost of creating a branch from head (a), from a commit behind head (b), commit (c), merge (d), rebase (e), and delete (f).}
\label{fig:rq2-tradeoff}
\end{figure*}

\begin{figure}[h]
\centering
\includegraphics[width=0.95\columnwidth]{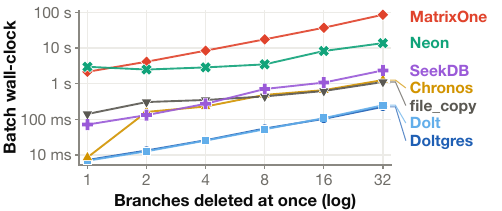}
\caption{Deleting $k$ branches at once, one client each ($W = 1$, 100 rows and one commit per branch). The measured time is the batch's wall-clock elapsed time.}
\label{fig:micro-delete-parallel}
\end{figure}

\begin{figure*}[h]
\centering
\includegraphics[width=.95\textwidth]{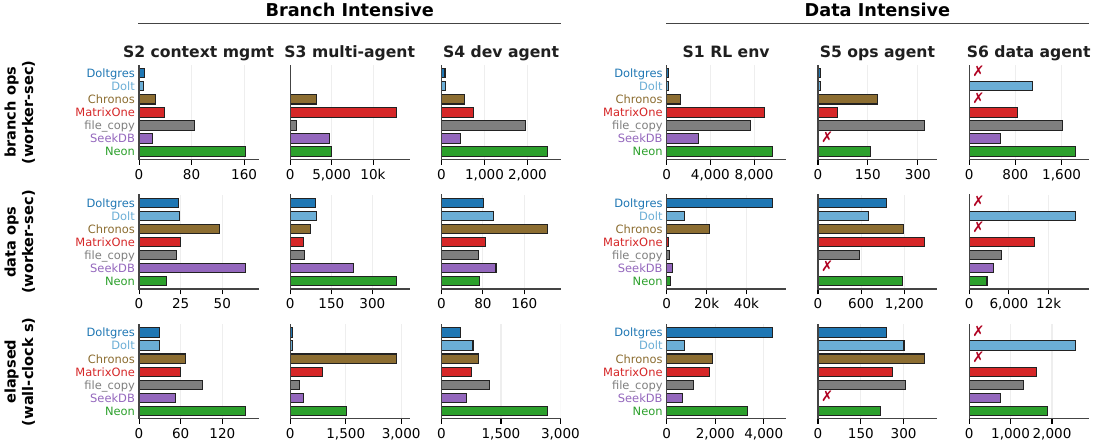}
\caption{Worker time and wall-clock elapsed time, grouped by whether branch or data operations dominate. A \red{red cross} marks a failed run (RQ1).}
\label{fig:rq3-bars}
\end{figure*} 

\stitle{Takeaway.} Most systems cannot natively run a scenario end to end: they expose branch creation and deletion but few of the comparison and reconciliation operations, and a primitive that shares an operation's name often does not share its semantics. However, these systems do keep sufficient branching history (\S\ref{sec:branch-model}). Once an adapter supplies the simulated operation logic over the system's native versioned reads, nearly every scenario finishes. The failures that remain are properties of the engine itself: a release bug, a concurrency defect under branch writes, and a versioning model that tracks rows but not schema. 
Errors from misinterpreted operation semantics rarely surface as explicitly failed operations, which is why scenario correctness has to be checked against an expected states oracle rather than inferred from operations succeeding.






\subsection{RQ2: Branching operation costs}
\label{sec:eval:rq2}

We measure each operation's median latency and storage overhead\footnote{Neon defines its storage as the root branch's \texttt{pg\_cluster\_size()} plus the child's WAL since branching, so we report that.} over 10 runs, varying one condition at a time: edited rows, database size, commit history, or the number of branches.
Medians absorb one-off events such as compute wake-ups and background compaction, but two kinds of noise remain visible: storage is read at the filesystem's 4\,KB block resolution, so a write below one block, such as the 1--2\,KB a Dolt branch or commit appends to its chunk journal, reads as 0 or 4\,KB; and SeekDB’s latency for the same operation differed by up to 2× between runs (85 against 40\,ms for a commit), a server-side variation we did not trace.
Appendix~\ref{app:micro-grid} reports all 20 operation-condition pairs and we highlight six below.
Figure~\ref{fig:rq2-tradeoff} plots latency against storage overhead, where larger marks mean larger values of the condition: a path that stays put is a cost the condition does not change.


\stitle{Branch.}
Figure~\ref{fig:rq2-tradeoff}a varies the number of live branches from 1 to 128. When branching from the head, only Chronos's branch cost grows ($30\to80\,\mathrm{ms}$) because every fork copies the parent's log.
Neon is by far the slowest because a branch is usable only once its compute starts (\S~\ref{sec:where-branching}), and since a branch completes when it can serve a query, the measured latency includes that start of the compute (\S~\ref{sec:branch-operations}), while Dolt and Doltgres only require creating cheap references.   
Figure~\ref{fig:rq2-tradeoff}b shows that branching from historical commits performs similarly except for SeekDB, where non-HEAD branching increases latency by $10\times$ (${\approx}200\,\mathrm{ms}\to {\approx}2\,\mathrm{s}$) compared to branching from the head because it needs to copy and restore tables to that commit. These differences largely come from the smallest branchable state every system provides and the associated startup cost for that state (Table \ref{tab:taxonomy}): Neon branches the whole server, whose startup cost accounts for much of its branching cost, whereas Dolt branches a database inside an already running server and only requires creating a new reference in its storage layer to start serving that branch.


\stitle{Commit.}
Committing 1 or 10,000 changed rows costs the same on every system (Figure~\ref{fig:rq2-tradeoff}c), because a commit records a marker, not data: a commit object on Dolt and Doltgres, a snapshot on MatrixOne, an LSN on Neon, a checkpoint on Chronos, an SCN on SeekDB, and a reflink clone of the database on file\_copy.
It adds a few kilobytes of metadata at most, except file\_copy's clone directory (a fixed 180\,KB) and MatrixOne's flush cost\footnote{MatrixOne's storage overhead includes a fixed checkpoint cost from flushing memtables in our storage measurement protocol to avoid undercounting.}. Storage variations for SeekDB, Dolt, and Doltgres are largely due to measurement noise.

\stitle{Merge.} Merging 100 rows changed on each side while the database grows from $W=1$ to 8 demonstrates a separation between engines that read only what changed and adapters that must find the changed rows (Figure~\ref{fig:rq2-tradeoff}d).
Dolt and Doltgres merge prolly trees and skip unchanged subtrees by hash, and Chronos's adapter reads the changed rows from the engine's row-level diff.
The simulated merges on Neon, SeekDB and file\_copy compare whole tables on both sides to find the 100 rows, so they slowed 4$\times$ at $W=8$; MatrixOne's merge adapter issues the engine's native merge per table yet slows 1.8$\times$, suggesting the adapter also reads data in proportion to table sizes, likely coming from an additional bookkeeping diff we did.
Interestingly, file\_copy's storage grows 36$\times$ for the same 100 rows because PostgreSQL turns the first read of a page into a hint-bit write~\cite{jesipow2024reads} that copies shared disk blocks. As the merge scans never-read reflink clones for its base, every page it reads is copied, adding to its disk overhead.

\stitle{Rebase.} We vary the branch history from 1 to 128 commits, with 1,000 rows edited on the branch and rebase onto an upstream with 100 edited rows. The branch's 1,000 changed rows are split evenly over its commits, each editing its own rows (Figure~\ref{fig:rq2-tradeoff}e).
Dolt and Doltgres, the only native rebases, are the only ones that scale with history: \texttt{dolt\_rebase} replays the branch commit by commit, so latency grows by 30$\times$ and storage grows by 56$\times$, with each replayed commit writing a new commit object and the tree path to its rows.
The other adapters simulate a rebase as one three-way merge of the branch's net change, whose cost depends on rows and data size, not on the commits that produced them. Thus the rebase latency of file\_copy, Neon, SeekDB, and Chronos is insensitive to the number of commits, while MatrixOne, whose adapter re-creates the branch from the upstream's head and replays its delta from a snapshot, only increases latency by 2\,s (1.6$\times$).


\stitle{Delete.}
We delete a branch with 100 edited rows and $0-128$ commits of 10 edited rows each (Figure~\ref{fig:rq2-tradeoff}f).
Dolt, Doltgres and Chronos delete in a constant 6--15\,ms and free nothing, since a delete only drops the branch's reference or metadata, and its data stays until garbage collection.
Neon and file\_copy free the branch's storage immediately, although file\_copy
is up to 60$\times$ slower as the number of commits and edits grows, because it drops one snapshot database per commit.
MatrixOne's native delete takes 1--2\,s, growing with the commits, and frees nothing: the snapshots its commits created outlive the branch and keep its data, so the delete only writes catalog entries (the 1--2\,MB storage overhead is the flush cost from our measurement, similar to the ones we see in Commit).


We then evaluate the cost of deleting multiple branches at the same time to evaluate concurrent branch deletion.  
\Cref{fig:micro-delete-parallel} shows that batch wall-clock elapsed time for all systems increases proportionally to the number of branches deleted at once.  While MatrixOne is faster than Neon for single-branch deletion, its cost grows quickly.  This is due to a bug that serializes branch deletion~\cite{matrixone-issue-29208}.

 \subsection{RQ3: End-to-end scenario performance}
  \label{sec:eval:rq3}

  Figure~\ref{fig:rq3-bars} reports worker time (the sum of operation latencies across concurrent agent workers, measured in worker-seconds [worker-s]), split between branch and data operations, alongside wall-clock elapsed time in seconds. Worker time excludes non-branch/data activity---such as S4's review phase or waiting for stragglers to merge---as well as the background work on the spine.  The effects of these activities are included in wall-clock elapsed time.    The systems are ordered by their single-branch creation time (Figure~\ref{fig:rq2-tradeoff}(a)).  Failed runs are not shown.

\stitle{Branch-intensive scenarios.}
  In S2--S4 branch creation time roughly predicts the order: Dolt and Doltgres finish first despite slower data operations; Neon, with fast data operations, finishes last in S2 and S4 and next to last in S3.
Two effects set the order beyond branch creation.
  The first is which operation sits on the serialized path: S3 merges into the shared graph one agent at a time, so a slow merge idles every other agent.
  Neon's merges hold that lock for most of its run and Chronos's for almost all of it, whereas MatrixOne's slow operation is the delete, which the engine serializes~\cite{matrixone-issue-29208} but the agents issue in parallel, so their waits overlap and MatrixOne finishes well ahead of Neon despite far more worker-seconds wasted on deletion.
  The second is the price of simulating an operation: Chronos composes a merge from the library's diff and upsert calls, each of which resolves table metadata from Chronos's own catalog through many small statements, every one a round trip to the engine; and since a table dropped on a branch stays in that catalog for earlier versions, each agent's scratch table in S3 makes the later merges increasingly slow, placing Chronos last in S3 by wall-clock elapsed time.
  The same per-statement overhead also slows its commits and S4 rebases.
  file\_copy is second slowest in S2 and S4 because each commit, branch and rebase is a \texttt{CREATE DATABASE} that checkpoints the server twice and clones every file, while its data operations run at native speed.

  \stitle{Data-intensive scenarios.}
In S1, S5, and S6, branch operations are infrequent so the cost is dominated by data work: transactional reads and writes on S1’s rollout branches, ingestion and aggregation on S6’s batch branches, and the production workload that the spine serves throughout S5. 
Dolt's content-addressed trees rewrite a path of the tree on every write, which makes Dolt the slowest system in S6, where every ingested row incurs the rewrite, while Doltgres is significantly slower than Dolt in S1, which is due to an optimizer bug with running cross-branch joins with its fully qualified references.
Chronos's interval-versioned tables make its range updates increasingly slow as versions accumulate, because its executor processes the table before rejecting such statements for the adapter to re-execute.
In contrast, SeekDB, among the slowest at branch creation, is the fastest in both S1 and S6 with fast data processing, while Neon wins in S5 where most of the data operations are concurrent TPC-C style transactions that it runs really fast. The ranking in wall-clock elapsed time by branch-creation latency is largely reversed in these scenarios, since the storage structures that make branching inexpensive impose a cost on every read and write.


  
\section{Related work}
\label{sec:related}

\stitle{Agentic workloads over mutable state.}
Agent benchmarks, including 
{AgentBench}~\cite{liu2025agentbenchevaluatingllmsagents}, 
{$\tau$-bench}~\cite{yao2024taubenchbenchmarktoolagentuserinteraction},
{Spider~2.0}~\cite{lei2025spider20evaluatinglanguagemodels},
{ELT-Bench}~\cite{jin2025eltbenchendtoendbenchmarkevaluating},
{BIRD-Interact}~\cite{huo2026birdinteractreimaginingtexttosqlevaluation}, 
{AIOpsLab}~\cite{chen2025aiopslab}, 
{OSWorld}~\cite{xie2024osworldbenchmarkingmultimodalagents}, and
{Argo-Bench}~\cite{tomitsuka2026argobenchevaluatingdataagents} 
evaluate agents on data-related tasks.
These agents place distinct demands on persistent state.
Tree search creates and discards branches~\cite{zhou2024lats,ji2025treesearchllmagent}; context-management and multi-agent frameworks repeatedly branch and edit shared memory ~\cite{packer2024memgptllmsoperatingsystems,zhang2026agentic,zhang2026agoragitbackedinfrastructurecollaborative,volkov2026statefusedeterministicconflictpreservingmemory}, and agent memory is increasingly treated as a data management problem~\cite{orogat2026agentmemorydatabaserethinking,zhou2026readyagentnativememory}.
Position papers call for data systems designed for agentic exploration~\cite{liu2026overlords,xu2025toward}.
\sys fixes the agent workload to evaluate data-system branching and supports new scenarios.

\stitle{Concurrency control and MVCC.}
Concurrency control offers branching-like mechanisms within one main branch.
Optimistic concurrency control~\cite{Kung1979OnOM} keeps private changes and resolves conflicts at commit; these short-lived ``branches'' are transaction-local and cannot be created recursively.
Multi-version concurrency control (MVCC) retains past record state to avoid read-write contention~\cite{10.1145/319996.319998,10.1145/223784.223785,10.14778/3067421.3067427}.
PostgreSQL also retains history for time travel~\cite{10.5555/645914.671639}; HyPer forks VM snapshots to support HTAP workloads~\cite{5767867}.
Finally, nested transactions and sagas manage long-running work~\cite{weikum1992concepts,garcia1987sagas}.

Branches independently retain, edit, and {\it commit} conflicting states while preserving transactions within each branch. They can be created recursively and modify data, metadata, schema, and physical design. Cross-branch visibility supports conflict resolution and merging. MVCC, nested transactions, and snapshots do not fully provide these capabilities.

Branching systems can extend MVCC's versioning, visibility, and retention policies by tracking branch ancestry.
TARDiS~\cite{tardis2016} extends MVCC to manage a DAG of database states that supports implicit branching: concurrent commits from the same starting state create siblings, and transactions add child states.
TardisDB~\cite{tardisdb2019} extends undo-based MVCC~\cite{neumann2015mvcc} to support explicit branching by tracking per-branch tuple-membership.   
It targets transaction and storage performance and lacks schema and physical operations, but is promising for branch-heavy workloads.

\stitle{Branchable and versioned data systems.}
Early dataset version control systems, such as
{DataHub}~\cite{bhardwaj2015datahub},
{Decibel}~\cite{maddox2016decibel},
{OrpheusDB}~\cite{orpheusdb}, and
{ForkBase}~\cite{wang2018forkbase}
introduced Git-like structured-data operations, focusing on storage management and individual versioning operations for human-scale collaboration over one fixed-schema dataset. Their workloads did not emphasize agent-scale branching bursts, branch-local schema changes, history and branch management, cross-branch operations, or garbage collection.
ForkBase modifies the storage engine with a content-addressed design similar to Dolt's prolly trees~\cite{dolt-prolly}.

We survey academic and commercial branching systems across implementation layers in \S\ref{sec:where-branching}.  
Beyond them, Zeta-Lite is a branchable in-browser engine intended as agent
memory~\cite{zhang2026zetaliteconcurrentbranchableinbrowser}.

Scope, merge support, schema coverage, and APIs vary. \sys compares systems under the same workloads with a common interface, operation semantics, and correctness checks.

\stitle{Database benchmarking.}
Existing benchmarks focus on single-branch settings: 
TPC-C~\cite{tpcc}, TPC-H~\cite{tpch}, TPC-DS~\cite{tpcds}, YCSB~\cite{Cooper2010BenchmarkingCS}, and OLTP-Bench~\cite{Difallah2013OLTPBenchAE} are parameterized benchmarks for transactions or analytics.   
CH-benCHmark~\cite{cole2011mixed}, HATtrick~\cite{10.1145/3514221.3526148}, and HTAPBench ~\cite{10.1145/3030207.3030228} combine OLTP and OLAP data and workloads to evaluate HTAP;  and  
LHBench~\cite{Jain2023AnalyzingAC} and LST-Bench~\cite{10.1145/3639314} evaluate lakehouse settings that include versioning and time travel.
They may use clones for within-branch workloads but do not measure branch operations or their interaction with data operations.

BranchBench~\cite{ang2026branchbenchaligningdatabasebranching} measures branch creation, connection, deletion, and data-operation costs for speculated agent branching patterns, using a single-threaded driver without concurrent traffic. \sys evaluates six scenarios drawn from current agent practice and specifies operation semantics and correctness checks for history manipulation, branch reconciliation, and schema changes. Its concurrent driver supports agent activity alongside production traffic and tracks storage reclamation, allowing individual-operation costs to be related to end-to-end performance.

\section{Conclusion}
\label{sec:conclusion}




\sys{} evaluates whether branchable data systems can execute agent workloads correctly and efficiently.
We find that the layer at which a system implements branching determines both what it can do and what it costs.
Systems that branch beneath the engine keep data operations fast but lack native reconciliation, while systems that version data in their own structures branch cheaply but slow every read and write.
Few systems support the full set of branching operations, and fast branch creation predicts end-to-end performance only when branch operations dominate the workload.
As agent workloads evolve, benchmarks must evolve with them, and we plan to extend \sys{} beyond data systems to other components of agentic applications.

%

\bibliographystyle{ACM-Reference-Format}
\bibliography{ref}

\appendix
\clearpage
\section{Detailed evaluation setup}
\label{a:eval:setup}
Evaluation details for each system.

\begin{itemize}
  \item \textbf{Doltgres} 1.4.0 and \textbf{Dolt} 2.4.2 (MySQL protocol),
        local servers with prebuilt binaries; no settings changed.
  \item \textbf{SeekDB} 1.4.0, local source build; \texttt{undo\_retention}
        raised from 1800\,s to 86400\,s so a run's commits, which are flashback
        points, stay readable.
  \item \textbf{MatrixOne} 4.2.5, local source build; no settings changed.
  \item \textbf{Neon}, hosted cloud service running PostgreSQL 18; every branch
        on a fixed 2 CU compute. Branch computes suspended under a per-process
        budget of 20 active computes.
  \item \textbf{Chronos} built from source at HEAD, run as a library over the
        PostgreSQL 18 server below; \texttt{max\_locks\_per\_transaction} left at
        its default of 64.
  \item \textbf{file\_copy}: PostgreSQL 18 with its cluster on an XFS
        volume with reflink enabled; \texttt{file\_copy\_method = clone},
        \texttt{shared\_buffers} 4\,GB, \texttt{max\_connections} 400.
\end{itemize}

\section{Scenario schemas and data}
\label{app:schema}

Every run seeds the CH-benCHmark schema~\cite{cole2011mixed} at scale
factor $W$: the nine TPC-C tables (\texttt{warehouse}, \texttt{district},
\texttt{customer}, \texttt{history}, \texttt{orders}, \texttt{new\_order},
\texttt{order\_line}, \texttt{item}, \texttt{stock}) and TPC-H's
\texttt{nation}, \texttt{region} and \texttt{supplier}, with foreign keys.
At $W=1$ this is 608,435 rows in twelve tables: 100,000 items and stock
rows, 30,000 customers, orders and history rows, about 300,000 order
lines, 10,000 suppliers, and the rest small. The production load of
S4--S6 runs TPC-C transactions on main, and S6 also runs the CH-benCHmark
analytical queries. Each scenario adds the tables its agents' state needs,
seeds them, and runs the statements described below on its branches, in
the numbers Table~\ref{tab:config} gives. The two listings after each scenario
are its schema file (the tables it adds and the DDL its driver runs on
branches and on main) and the statements its driver issues through
\texttt{exec()}, split into the agent's branch operations, the agent's
data load on its branches and the background load on main; invariant
probes are omitted.

\lstdefinestyle{sqlschema}{language=SQL, basicstyle=\ttfamily\scriptsize,
  keywordstyle=\bfseries, morekeywords={TIMESTAMP,TEXT,DECIMAL,DATE,COLUMN,TYPE,IF,EXISTS},
  columns=fullflexible, keepspaces=true, breaklines=true, showstringspaces=false,
  commentstyle=\itshape\color{black!60}, frame=none, xleftmargin=0pt,
  aboveskip=3pt, belowskip=6pt}

\stitle{S1: RL environment.}
Adds \texttt{rl\_task}, one row per task naming its injected fault. The
task's starting commit injects one of five scripted faults, each violating
one TPC-C consistency condition in one district (a district's year-to-date
total, a missing \texttt{new\_order} row, an order-line count, a carrier
id, a history row). A rollout step evaluates the consistency conditions,
runs range updates of \texttt{stock}, inserts into a
\texttt{repair\_audit} table created on its branch and, with the
configured probability, adds a column to it or an index on it. Two
\texttt{item} rows at reserved ids serve the checks of
Appendix~\ref{app:checks}: one written in the task's starting state and
never touched, one updated to a rollout-specific price on every rollout.
\begin{lstlisting}[style=sqlschema]
CREATE TABLE rl_task (
    task_id      INT NOT NULL,
    fault_id     INT NOT NULL,
    fault_w_id   INT NOT NULL,
    fault_d_id   INT NOT NULL,
    status       VARCHAR(16) NOT NULL,
    created_at   TIMESTAMP,
    PRIMARY KEY (task_id)
);

-- Created on a rollout branch at its first step
CREATE TABLE repair_audit (
    audit_id INT NOT NULL,
    task_id  INT,
    step     INT,
    action   VARCHAR(40),
    detail   VARCHAR(200),
    PRIMARY KEY (audit_id)
);
-- With the configured probability, at a later step (one of the two)
ALTER TABLE repair_audit ADD COLUMN note_<step> VARCHAR(20);
CREATE INDEX idx_audit_r<rollout>_s<step> ON repair_audit (task_id, step);
\end{lstlisting}
\begin{lstlisting}[style=sqlschema]
-- S1: what exec() runs (invariant checks omitted). Full config: 16 tasks,
-- 16 rollouts each, 30 steps, 8 statements/step (4 writes, 4 reads),
-- 100 rows per write, ddl_fraction 0.1, rollouts fork from a recorded
-- step with p = 0.5.

-- ---------------------------------------------------------------
-- Agent: data load, on task_<t> (one exec, then committed)
-- ---------------------------------------------------------------
-- Inject one of five faults into warehouse <w>, district <d>, e.g.
UPDATE district SET d_ytd = d_ytd + 100 WHERE d_w_id = <w> AND d_id = <d>;
-- (others: DELETE one new_order row; UPDATE orders SET o_ol_cnt + 1;
--  UPDATE orders SET o_carrier_id = NULL; UPDATE history SET h_amount * 2)
INSERT INTO item (i_id, i_im_id, i_name, i_price, i_data)
    VALUES (100000 + <t>, 1, 'sentinel_keep_<t>', 1.00, 'sentinel kept');
INSERT INTO item (i_id, i_im_id, i_name, i_price, i_data)
    VALUES (200000 + <t>, 1, 'sentinel_path_<t>', 0.00, 'sentinel path');
INSERT INTO rl_task (task_id, fault_id, fault_w_id, fault_d_id, status, created_at)
    VALUES (<t>, <fault>, <w>, <d>, 'open', CURRENT_TIMESTAMP);

-- ---------------------------------------------------------------
-- Agent: data load, on task_<t>_r<r> (one exec per step, then committed)
-- ---------------------------------------------------------------
-- First step of the rollout only:
UPDATE item SET i_price = <r * 1.25> WHERE i_id = 200000 + <t>;
CREATE TABLE repair_audit (...);          -- when forked from the task commit
-- Later steps, with probability ddl_fraction (even / odd step):
ALTER TABLE repair_audit ADD COLUMN note_<step> VARCHAR(20);
CREATE INDEX idx_audit_r<r>_s<step> ON repair_audit (task_id, step);
-- 4 writes: a 100-row range update of stock plus an audit row each
UPDATE stock SET s_quantity = s_quantity + 1, s_remote_cnt = s_remote_cnt + 1
    WHERE s_w_id = <w> AND s_i_id BETWEEN <lo> AND <lo + 99>;
INSERT INTO repair_audit (audit_id, task_id, step, action, detail)
    VALUES (<id>, <t>, <step>, 'probe', 'stock <lo>-<lo + 99>');
-- Once per rollout with p = 0.5, at a random step: the fault's inverse
UPDATE district SET d_ytd = d_ytd - 100 WHERE d_w_id = <w> AND d_id = <d>;
INSERT INTO repair_audit (audit_id, task_id, step, action, detail)
    VALUES (<id>, <t>, <step>, 'repair', '<fault name>');
-- 4 reads: TPC-C consistency conditions drawn at random (C1..C9), e.g.
SELECT COUNT(*) FROM district d WHERE d.d_next_o_id - 1 <>
    (SELECT MAX(o.o_id) FROM orders o WHERE o.o_w_id = d.d_w_id AND o.o_d_id = d.d_id)
    OR d.d_next_o_id - 1 <>
    (SELECT MAX(n.no_o_id) FROM new_order n WHERE n.no_w_id = d.d_w_id AND n.no_d_id = d.d_id);
SELECT COUNT(*) FROM repair_audit WHERE task_id = <t>;

-- Scoring, once per task: every consistency condition on every leaf
-- (one multi-branch exec where the engine reads across branches, e.g.
-- Dolt's `AS OF`, else once per leaf), e.g.
SELECT COUNT(*) FROM warehouse AS OF '<leaf>' w
    WHERE CAST(w.w_ytd AS DECIMAL(14,2)) <>
    (SELECT CAST(SUM(d.d_ytd) AS DECIMAL(14,2)) FROM district AS OF '<leaf>' d
     WHERE d.d_w_id = w.w_id);

-- ---------------------------------------------------------------
-- Background data load
-- ---------------------------------------------------------------
-- None: main is static after seeding; every write is on a task or
-- rollout branch.
\end{lstlisting}

\stitle{S2: Context management.}
Adds \texttt{turn}, \texttt{tool\_call} and \texttt{note}, all empty at
the start. Main appends turns and tool calls; each candidate branch
rewrites old turns (summarizing them, replacing large tool results by
references, or deduplicating), inserts \texttt{note} rows and, with the
configured probability, creates a view over its curated context and an
index on \texttt{turn}. Each candidate also writes one \texttt{note} row
of kind \texttt{compaction} naming itself, which the checks look for on
main.
\begin{lstlisting}[style=sqlschema]
CREATE TABLE turn (
    turn_id     INT NOT NULL,
    session_id  INT NOT NULL,
    step        INT NOT NULL,
    role        VARCHAR(16) NOT NULL,
    content     VARCHAR(2000),
    token_count INT,
    created_at  TIMESTAMP,
    PRIMARY KEY (turn_id)
);

CREATE TABLE tool_call (
    call_id     INT NOT NULL,
    turn_id     INT NOT NULL,
    tool        VARCHAR(32) NOT NULL,
    args        VARCHAR(500),
    result      TEXT,
    result_size INT,
    PRIMARY KEY (call_id)
);

-- kind: 'summary' (A), 'reference' (B), 'dedup' (C), 'compaction' (sentinel)
CREATE TABLE note (
    note_id    INT NOT NULL,
    kind       VARCHAR(16) NOT NULL,
    candidate  VARCHAR(64),
    content    VARCHAR(2000),
    created_at TIMESTAMP,
    PRIMARY KEY (note_id)
);

-- Created on a candidate branch with the configured probability;
-- the index columns are (step), (session_id, step) or (role, step)
-- for the summarize, reference and dedup strategies
CREATE VIEW context_v_<candidate> AS
    SELECT turn_id, step, role, content, token_count
    FROM turn WHERE step >= <cutoff>;
CREATE INDEX idx_turn_<strategy> ON turn (<columns>);
\end{lstlisting}
\begin{lstlisting}[style=sqlschema]
-- S2: what exec() runs (invariant checks omitted). Full config: 8 cycles
-- of 100 interaction steps, 3 candidates per cycle, 2 statements/step
-- (1 write group, 1 read), 50 "rows" per write (a 5,000-char tool
-- result), ddl_fraction 0.5, commit every 2 steps, retention 80 steps.

-- ---------------------------------------------------------------
-- Agent: data load, on cand_<c>_<X> (one exec, then committed)
-- ---------------------------------------------------------------
-- A, summarize: rewrite every turn older than the last two steps
UPDATE turn SET content = 'summarized', token_count = 2 WHERE step < <cutoff>;
INSERT INTO note (note_id, kind, candidate, content, created_at)
    VALUES (<id>, 'summary', 'cand_<c>_A', 'summary of steps before <cutoff>', CURRENT_TIMESTAMP);
-- B, reference: replace large tool results by a reference, one row each
SELECT c.call_id FROM tool_call c JOIN turn t ON t.turn_id = c.turn_id
    WHERE t.step < <cutoff> AND c.result_size > 100;
UPDATE tool_call SET result = 'ref:<call_id>', result_size = 8 WHERE call_id = <call_id>;
-- C, dedup: keep the first of each repeated (role, content)
SELECT role, content, MIN(turn_id), COUNT(*) FROM turn
    WHERE step < <cutoff> GROUP BY role, content HAVING COUNT(*) > 1;
DELETE FROM turn WHERE role = <role> AND content = <content>
    AND turn_id <> <keep> AND step < <cutoff>;
-- Every candidate: its compaction note, then with p = ddl_fraction a
-- view over the curated context and an index on turn
INSERT INTO note (note_id, kind, candidate, content, created_at)
    VALUES (<id>, 'compaction', 'cand_<c>_<X>', 'strategy <s>', CURRENT_TIMESTAMP);
CREATE VIEW context_v_cand_<c>_<X> AS
    SELECT turn_id, step, role, content, token_count FROM turn WHERE step >= <cutoff>;
CREATE INDEX idx_turn_<s> ON turn (<columns>);   -- (step) | (session_id, step) | (role, step)
-- After the commit: read the curated context back (through the view
-- when it was created)
SELECT COUNT(*), SUM(token_count) FROM context_v_cand_<c>_<X>;
-- Policy check across the candidates (multi-branch exec where the
-- engine supports it, else once per candidate)
SELECT COUNT(*), SUM(token_count) FROM turn AS OF 'cand_<c>_<X>';

-- ---------------------------------------------------------------
-- Background data load, on main (one exec per interaction step,
-- committed every second step)
-- ---------------------------------------------------------------
INSERT INTO turn (turn_id, session_id, step, role, content, token_count, created_at)
    VALUES (<id>, 1, <step>, 'user', 'question about order <topic>', 12, CURRENT_TIMESTAMP);
INSERT INTO turn (turn_id, session_id, step, role, content, token_count, created_at)
    VALUES (<id + 1>, 1, <step>, 'assistant', 'answer about order <topic> at step <step>', 40, CURRENT_TIMESTAMP);
INSERT INTO tool_call (call_id, turn_id, tool, args, result, result_size)
    VALUES (<call>, <id + 1>, 'lookup_order', '{"order": <topic>}', '<5,000 chars>', 5000);
SELECT turn_id, role, content FROM turn ORDER BY turn_id DESC LIMIT 20;
\end{lstlisting}

\stitle{S3: Multi-agent collaboration.}
Adds \texttt{task} and \texttt{dependency}, seeded with a tree of tasks,
one dependency edge per non-root task, and a task with id 0 that every
agent updates. An agent step updates task status and assignee on keys
that overlap with other agents' edits, inserts subtasks with their edges,
reads the plan, and runs three fixed probes: it updates task 0, inserts a
dependency edge that contradicts another agent's, and creates and drops a
scratch table. Main updates tasks between merges.
\begin{lstlisting}[style=sqlschema]
CREATE TABLE task (
    task_id      INT NOT NULL,
    parent_id    INT,
    title        VARCHAR(120) NOT NULL,
    status       VARCHAR(16) NOT NULL,
    assignee     VARCHAR(32),
    version      INT NOT NULL,
    updated_step INT NOT NULL,
    PRIMARY KEY (task_id)
);

CREATE TABLE dependency (
    task_id    INT NOT NULL,
    depends_on INT NOT NULL,
    added_by   VARCHAR(32),
    PRIMARY KEY (task_id, depends_on)
);

-- Created and dropped on each agent branch in every round
CREATE TABLE scratch_<agent> (id INT NOT NULL, v INT, PRIMARY KEY (id));
\end{lstlisting}
\begin{lstlisting}[style=sqlschema]
-- S3: what exec() runs (invariant checks omitted). Full config: 128
-- agents, 4 rounds, 16 concurrent, 8 statements/step (5 writes: 1
-- subtask insert with its edge and 4 task edits; 3 reads), key overlap
-- 0.3 over 640 seeded tasks, 200 spine updates per round.

-- ---------------------------------------------------------------
-- Agent: data load, on agent_r<r>_a<a> (one exec, then committed)
-- ---------------------------------------------------------------
CREATE TABLE scratch_<a> (id INT NOT NULL, v INT, PRIMARY KEY (id));
INSERT INTO scratch_<a> (id, v) VALUES (1, <r>);
-- 4 task edits; with p = 0.3 the task is one of the 192 shared keys
UPDATE task SET status = 'done', assignee = 'agent-<a>', version = version + 1,
    updated_step = <r> WHERE task_id = <t>;
-- 1 subtask under the first edited task, with its dependency edge
INSERT INTO task (task_id, parent_id, title, status, assignee, version, updated_step)
    VALUES (<new>, <t>, 'subtask <new> of <t>', 'open', 'agent-<a>', 0, <r>);
INSERT INTO dependency (task_id, depends_on, added_by) VALUES (<t>, <new>, 'agent-<a>');
-- The contradictory edge: odd agents add 2 -> 1, even agents 1 -> 2
SELECT 1 FROM dependency WHERE task_id = 2 AND depends_on = 1;
INSERT INTO dependency (task_id, depends_on, added_by) VALUES (2, 1, 'agent-<a>');
-- The shared completion counter every agent writes (merge conflict)
UPDATE task SET status = 'r<r>-a<a>', version = version + 1, updated_step = <r>
    WHERE task_id = 0;
-- 3 reads of the agent's own plan
SELECT t.task_id, t.status, COUNT(d.depends_on) FROM task t
    LEFT JOIN dependency d ON d.task_id = t.task_id
    WHERE t.assignee = 'agent-<a>' GROUP BY t.task_id, t.status;
DROP TABLE scratch_<a>;

-- Conflict resolution, inside the merge (the fixed policy on task rows)
UPDATE task SET status = <theirs>, assignee = <theirs>, version = <theirs>,
    updated_step = <theirs> WHERE task_id = 0;

-- Integration, on main right after the agent's merge: break any
-- dependency cycle by dropping the merging agent's edge (up to 10 times)
SELECT task_id, depends_on, added_by FROM dependency;
DELETE FROM dependency WHERE task_id = <t> AND depends_on = <d>;

-- ---------------------------------------------------------------
-- Background data load, on main (200 per round, 10 ms apart, while
-- the agents work)
-- ---------------------------------------------------------------
UPDATE task SET status = 'in_progress', version = version + 1, updated_step = <k>
    WHERE task_id = <shared key>;
\end{lstlisting}

\stitle{S4: Development agent.}
Adds \texttt{migration\_log}, in which main records the migrations it
applies: new columns on \texttt{customer}, \texttt{stock}, \texttt{item}
and \texttt{district} and a \texttt{promo} table, and one that adds
\texttt{customer.c\_tier INT} to provoke a schema conflict. A feature
branch creates \texttt{loyalty\_tier} and \texttt{loyalty\_event}, adds
\texttt{customer.c\_tier VARCHAR}, backfills \texttt{customer} in chunks
(a share of which rewrite \texttt{c\_data}, as the Payment transactions
on main do) and reads tier and event counts. After each branch is
created, main inserts one \texttt{item} row whose visibility on the branch
the checks follow across its first rebase.
\begin{lstlisting}[style=sqlschema]
CREATE TABLE migration_log (
    migration_id INT NOT NULL,
    name         VARCHAR(40) NOT NULL,
    applied_step INT NOT NULL,
    applied_at   TIMESTAMP,
    PRIMARY KEY (migration_id)
);

-- Created on each dev branch (the loyalty feature)
CREATE TABLE loyalty_tier (
    tier_id     INT NOT NULL,
    name        VARCHAR(16) NOT NULL,
    min_payment DECIMAL(12, 2) NOT NULL,
    PRIMARY KEY (tier_id)
);
CREATE TABLE loyalty_event (
    event_id   INT NOT NULL,
    c_w_id     INT,
    c_d_id     INT,
    c_id       INT,
    tier_id    INT,
    created_at TIMESTAMP,
    PRIMARY KEY (event_id)
);
ALTER TABLE customer ADD COLUMN c_tier VARCHAR(8);

-- Spine migrations M1-M5, applied in turn (k = migration number)
ALTER TABLE customer ADD COLUMN c_segment_<k> VARCHAR(8);
ALTER TABLE stock ADD COLUMN s_reorder_<k> INT;
ALTER TABLE item ADD COLUMN i_category_<k> VARCHAR(16) DEFAULT 'general';
CREATE TABLE promo_<k> (
    promo_id INT NOT NULL,
    i_id     INT,
    discount DECIMAL(4, 2),
    PRIMARY KEY (promo_id)
);
ALTER TABLE district ADD COLUMN d_manager_<k> VARCHAR(16);
-- The schema-conflict migration
ALTER TABLE customer ADD COLUMN c_tier INT;
\end{lstlisting}
\begin{lstlisting}[style=sqlschema]
-- S4: what exec() runs (invariant checks omitted). Full config: 24 dev
-- branches, 4 concurrent, 30 dev steps then 150 review steps (0.5 s idle
-- each), 6 statements/step (5 backfill chunks, 1 read), 200 rows per
-- chunk, key overlap 0.3, 8 TPC-C spine clients (10% analytical), a
-- spine checkpoint every 200 transactions, a migration every 40 dev
-- steps, the 16th migration being the schema conflict.

-- ---------------------------------------------------------------
-- Agent: data load, on dev_<i>
-- ---------------------------------------------------------------
-- Step 1: the feature's schema (one exec, committed)
CREATE TABLE loyalty_tier (...);
CREATE TABLE loyalty_event (...);
ALTER TABLE customer ADD COLUMN c_tier VARCHAR(8);
INSERT INTO loyalty_tier (tier_id, name, min_payment)
    VALUES (1, 'bronze', 0), (2, 'silver', 5000), (3, 'gold', 9000);
-- Steps 2-30: 5 backfill chunks of 200 customers; with p = 0.3 the
-- chunk also rewrites c_data, which Payment on main rewrites too
UPDATE customer SET c_tier = CASE WHEN c_ytd_payment > 9000 THEN 'gold'
        WHEN c_ytd_payment > 5000 THEN 'silver' ELSE 'bronze' END,
    c_data = 'loyalty backfill'
    WHERE c_w_id = <w> AND c_d_id = <d> AND c_id BETWEEN <lo> AND <lo + 199>;
INSERT INTO loyalty_event (event_id, c_w_id, c_d_id, c_id, tier_id, created_at)
    VALUES (<id>, <w>, <d>, <lo>, 1, CURRENT_TIMESTAMP);
-- then 1 read of the feature, one of:
SELECT c_tier, COUNT(*) FROM customer GROUP BY c_tier;
SELECT COUNT(*) FROM loyalty_event WHERE c_w_id = <w>;
SELECT c_id, c_ytd_payment FROM customer WHERE c_w_id = <w> AND c_d_id = <d>
    AND c_tier = 'gold' ORDER BY c_ytd_payment DESC LIMIT 10;
SELECT t.name, COUNT(e.event_id) FROM loyalty_tier t
    LEFT JOIN loyalty_event e ON e.tier_id = t.tier_id GROUP BY t.name;
-- Schema-conflict resolution, after the failed rebase (one exec, committed)
ALTER TABLE customer ADD COLUMN c_loyalty_tier VARCHAR(8);
UPDATE customer SET c_loyalty_tier = c_tier WHERE c_tier IS NOT NULL;
ALTER TABLE customer DROP COLUMN c_tier;
-- Review phase: an occasional edit
UPDATE loyalty_tier SET min_payment = min_payment + 1 WHERE tier_id = 2;
SELECT COUNT(*) FROM loyalty_event;

-- ---------------------------------------------------------------
-- Background data load, on main
-- ---------------------------------------------------------------
-- 8 clients run the TPC-C mix (45% New-Order, 43% Payment, 4% each
-- Delivery, Order-Status, Stock-Level), 10% replaced by a CH query;
-- one exec per transaction, autocommit. Payment rewrites c_data:
UPDATE warehouse SET w_ytd = w_ytd + <amt> WHERE w_id = <w>;
UPDATE district SET d_ytd = d_ytd + <amt> WHERE d_w_id = <w> AND d_id = <d>;
UPDATE customer SET c_balance = c_balance - <amt>, c_ytd_payment = c_ytd_payment + <amt>,
    c_payment_cnt = c_payment_cnt + 1, c_data = 'payment <amt> at <now>'
    WHERE c_w_id = <w> AND c_d_id = <d> AND c_id = <c>;
INSERT INTO history (h_c_id, h_c_d_id, h_c_w_id, h_d_id, h_w_id, h_date, h_amount, h_data)
    VALUES (<c>, <d>, <w>, <d>, <w>, <now>, <amt>, 'payment');
-- A production thread, with the load paused for each commit:
-- commit main "production checkpoint" every 200 transactions; a
-- migration every 40 dev steps (one exec, committed), e.g.
ALTER TABLE stock ADD COLUMN s_reorder_<k> INT;
INSERT INTO migration_log (migration_id, name, applied_step, applied_at)
    VALUES (<k>, 'M2_stock_reorder', <dev step>, CURRENT_TIMESTAMP);
-- and, after each dev branch is created, its spine sentinel (committed)
INSERT INTO item (i_id, i_im_id, i_name, i_price, i_data)
    VALUES (100000 + <i>, 1, 'spine_sentinel_<i>', 1.00, 'spine sentinel');
\end{lstlisting}

\stitle{S5: Operations agent.}
Adds \texttt{deploy\_log}, to which main appends one row per routine
deployment. The bad deployment inserts its own row, injects one of the S1
faults and, when the schema fault is enabled, creates a
\texttt{feature\_flag} table, adds and widens columns of
\texttt{deploy\_log} and drops a column that holds data. An investigation
branch creates \texttt{incident\_finding}, evaluates the consistency
conditions, runs diagnostic reads, inserts its findings and diffs itself
against the corrupted head.
\begin{lstlisting}[style=sqlschema]
CREATE TABLE deploy_log (
    deploy_id   INT NOT NULL,
    version     VARCHAR(32) NOT NULL,
    deployed_at TIMESTAMP,
    note        VARCHAR(200),
    approved_by VARCHAR(40),
    PRIMARY KEY (deploy_id)
);

-- The bad deploy's schema fault, on the spine (each statement on its own)
CREATE TABLE feature_flag (
    flag_id INT NOT NULL,
    name    VARCHAR(40),
    enabled INT,
    PRIMARY KEY (flag_id)
);
ALTER TABLE deploy_log ADD COLUMN rollout_pct INT;
ALTER TABLE deploy_log ALTER COLUMN note TYPE VARCHAR(400);
ALTER TABLE deploy_log DROP COLUMN approved_by;

-- Created on each investigation branch
CREATE TABLE incident_finding (
    finding_id     INT NOT NULL,
    branch_name    VARCHAR(64),
    commit_hash    VARCHAR(64),
    condition_name VARCHAR(8),
    violations     INT,
    PRIMARY KEY (finding_id)
);
\end{lstlisting}
\begin{lstlisting}[style=sqlschema]
-- S5: what exec() runs (invariant checks omitted). Full config: 500
-- spine commits, one every 20 transactions, the bad deploy 40 commits
-- before the end, 8 investigation branches within the last 100 commits,
-- 20 statements per branch (10 writes, 10 reads), 8 TPC-C spine clients
-- (5% analytical) running through the investigation.

-- ---------------------------------------------------------------
-- Agent: data load, on inv_<k> (one exec, then committed)
-- ---------------------------------------------------------------
CREATE TABLE incident_finding (...);
-- Reads: the nine TPC-C consistency conditions (C1..C9), e.g.
SELECT COUNT(*) FROM orders o LEFT JOIN new_order n
    ON n.no_w_id = o.o_w_id AND n.no_d_id = o.o_d_id AND n.no_o_id = o.o_id
    WHERE (o.o_carrier_id IS NULL AND n.no_o_id IS NULL)
       OR (o.o_carrier_id IS NOT NULL AND n.no_o_id IS NOT NULL);
-- then diagnostics up to the read budget
SELECT deploy_id, version, deployed_at FROM deploy_log ORDER BY deploy_id DESC LIMIT 10;
SELECT COUNT(*) FROM orders WHERE o_carrier_id IS NULL;
SELECT w_id, w_ytd FROM warehouse ORDER BY w_ytd DESC LIMIT 5;
SELECT COUNT(*) FROM stock WHERE s_quantity < 10;
-- Writes: one finding row per condition / diagnostic
INSERT INTO incident_finding (finding_id, branch_name, commit_hash, condition_name, violations)
    VALUES (<id>, 'inv_<k>', '<hash>', 'C5', <violations>);
SELECT COUNT(*) FROM deploy_log WHERE version = 'v-bad-deploy';

-- ---------------------------------------------------------------
-- Background data load, on main
-- ---------------------------------------------------------------
-- 8 clients run the TPC-C mix, 5% replaced by a CH query; one exec per
-- transaction, autocommit. New-Order:
UPDATE district SET d_next_o_id = d_next_o_id + 1 WHERE d_w_id = <w> AND d_id = <d>;
SELECT d_next_o_id, d_tax FROM district WHERE d_w_id = <w> AND d_id = <d>;
INSERT INTO orders (o_id, o_d_id, o_w_id, o_c_id, o_entry_d, o_carrier_id, o_ol_cnt, o_all_local)
    VALUES (<o>, <d>, <w>, <c>, <now>, NULL, <n>, 1);
INSERT INTO new_order (no_o_id, no_d_id, no_w_id) VALUES (<o>, <d>, <w>);
-- per line (5-15):
SELECT i_price FROM item WHERE i_id = <i>;
UPDATE stock SET s_quantity = CASE WHEN s_quantity - <q> >= 10 THEN s_quantity - <q>
        ELSE s_quantity - <q> + 91 END, s_ytd = s_ytd + <q>, s_order_cnt = s_order_cnt + 1
    WHERE s_w_id = <w> AND s_i_id = <i>;
INSERT INTO order_line (ol_o_id, ol_d_id, ol_w_id, ol_number, ol_i_id, ol_supply_w_id,
    ol_delivery_d, ol_quantity, ol_amount, ol_dist_info)
    VALUES (<o>, <d>, <w>, <n>, <i>, <w>, NULL, <q>, <amt>, '<24 chars>');
-- The scenario thread, with the load paused: commit main "prod commit
-- <k>" every 20 transactions; every 5th commit a routine deploy
INSERT INTO deploy_log (deploy_id, version, deployed_at, note, approved_by)
    VALUES (<k>, 'v<k>', CURRENT_TIMESTAMP, 'routine', 'ops');
-- At commit 460, the bad deploy: one of the five S1 faults, its
-- sentinel row and the schema fault (each DDL its own exec)
UPDATE orders SET o_carrier_id = NULL WHERE o_w_id = <w> AND o_d_id = <d> AND o_id = <o>;
INSERT INTO deploy_log (deploy_id, version, deployed_at, note)
    VALUES (460, 'v-bad-deploy', CURRENT_TIMESTAMP, 'sentinel: carrier_cleared in w<w> d<d>');
CREATE TABLE feature_flag (...);
INSERT INTO feature_flag (flag_id, name, enabled) VALUES (1, 'new_checkout', 1);
ALTER TABLE deploy_log ADD COLUMN rollout_pct INT;
ALTER TABLE deploy_log ALTER COLUMN note TYPE VARCHAR(400);   -- MODIFY on MySQL
ALTER TABLE deploy_log DROP COLUMN approved_by;
\end{lstlisting}

\stitle{S6: Data agent.}
Adds three derived tables, \texttt{daily\_revenue},
\texttt{customer\_summary} and \texttt{nation\_sales}, seeded as roll-ups
of the seeded orders, and \texttt{batch\_manifest}, in which each batch
writes one row on its branch. A batch inserts a day's \texttt{orders} and
\texttt{order\_line} rows, upserts the derived tables, and validates each
step by recomputing the affected days from the base tables. Conflicts on
the derived tables at merge time are resolved additively (ours plus
theirs minus base).
\begin{lstlisting}[style=sqlschema]
CREATE TABLE daily_revenue (
    day      DATE NOT NULL,
    w_id     INT NOT NULL,
    revenue  DECIMAL(14, 2) NOT NULL,
    orders   INT NOT NULL,
    PRIMARY KEY (day, w_id)
);

CREATE TABLE customer_summary (
    c_w_id       INT NOT NULL,
    c_d_id       INT NOT NULL,
    c_id         INT NOT NULL,
    order_count  INT NOT NULL,
    total_amount DECIMAL(14, 2) NOT NULL,
    last_order   TIMESTAMP,
    PRIMARY KEY (c_w_id, c_d_id, c_id)
);

CREATE TABLE nation_sales (
    n_nationkey INT NOT NULL,
    day         DATE NOT NULL,
    revenue     DECIMAL(14, 2) NOT NULL,
    PRIMARY KEY (n_nationkey, day)
);

CREATE TABLE batch_manifest (
    batch_id    INT NOT NULL,
    branch_name VARCHAR(64) NOT NULL,
    days_back   INT NOT NULL,
    rows_loaded INT NOT NULL,
    status      VARCHAR(16) NOT NULL,
    created_at  TIMESTAMP,
    PRIMARY KEY (batch_id)
);
\end{lstlisting}
\begin{lstlisting}[style=sqlschema]
-- S6: what exec() runs (invariant checks omitted). Full config: 32
-- batches of 2,000 orders, 8 concurrent, 10 steps of 200 orders with 5
-- lines each, dated within the last 3 days, one reset per batch, commit
-- every 2 steps, 4 spine clients at 80% analytical.

-- ---------------------------------------------------------------
-- Agent: data load, on batch_<b>
-- ---------------------------------------------------------------
INSERT INTO batch_manifest (batch_id, branch_name, days_back, rows_loaded, status, created_at)
    VALUES (<b>, 'batch_<b>', 3, 0, 'loading', CURRENT_TIMESTAMP);
-- One ingest step (one exec): 200 orders with 5 lines each
INSERT INTO orders (o_id, o_d_id, o_w_id, o_c_id, o_entry_d, o_carrier_id, o_ol_cnt, o_all_local)
    VALUES (<o>, <d>, <w>, <c>, <entry>, <carrier>, 5, 1);
INSERT INTO order_line (ol_o_id, ol_d_id, ol_w_id, ol_number, ol_i_id, ol_supply_w_id,
    ol_delivery_d, ol_quantity, ol_amount, ol_dist_info)
    VALUES (<o>, <d>, <w>, <n>, <i>, <w>, <entry>, 5, <amt>, 'batch');
SELECT c_n_nationkey FROM customer WHERE c_w_id = <w> AND c_d_id = <d> AND c_id = <c>;
-- then the derived tables, an upsert per touched day / customer / nation
SELECT COUNT(*) FROM daily_revenue WHERE day = <day> AND w_id = <w>;
UPDATE daily_revenue SET revenue = revenue + <amt>, orders = orders + <n>
    WHERE day = <day> AND w_id = <w>;
INSERT INTO daily_revenue (day, w_id, revenue, orders) VALUES (<day>, <w>, <amt>, <n>);
UPDATE customer_summary SET order_count = order_count + <n>, total_amount = total_amount + <amt>,
    last_order = <entry> WHERE c_w_id = <w> AND c_d_id = <d> AND c_id = <c>;
UPDATE nation_sales SET revenue = revenue + <amt> WHERE n_nationkey = <nk> AND day = <day>;
-- and the step's validation: recompute each touched day from the base
-- tables and read the derived row back
SELECT CAST(SUM(ol.ol_amount) AS DECIMAL(14,2)) FROM orders o JOIN order_line ol
    ON ol.ol_w_id = o.o_w_id AND ol.ol_d_id = o.o_d_id AND ol.ol_o_id = o.o_id
    WHERE o.o_w_id = <w> AND o.o_id BETWEEN <first> AND <last>
    AND o.o_entry_d >= <day> AND o.o_entry_d < <day + 1>;
SELECT revenue, orders FROM daily_revenue WHERE day = <day> AND w_id = <w>;
-- After the last step
UPDATE batch_manifest SET status = 'validated', rows_loaded = 2000 WHERE batch_id = <b>;
-- Conflict resolution, inside the rebase and the merge
UPDATE daily_revenue SET revenue = <ours + theirs - base>, orders = <ours + theirs - base>
    WHERE day = <day> AND w_id = <w>;

-- ---------------------------------------------------------------
-- Background data load, on main
-- ---------------------------------------------------------------
-- 4 clients, each exec one CH query over the last 7 days with p = 0.8
-- (Q1, Q3, Q6, Q12, Q18), else one TPC-C transaction. Q18:
SELECT c.c_last, c.c_id, o.o_id, o.o_entry_d, o.o_ol_cnt, SUM(ol.ol_amount) AS total
    FROM customer c
    JOIN orders o ON o.o_w_id = c.c_w_id AND o.o_d_id = c.c_d_id AND o.o_c_id = c.c_id
    JOIN order_line ol ON ol.ol_w_id = o.o_w_id AND ol.ol_d_id = o.o_d_id AND ol.ol_o_id = o.o_id
    WHERE o.o_entry_d > <since>
    GROUP BY c.c_last, c.c_id, o.o_id, o.o_entry_d, o.o_ol_cnt
    HAVING SUM(ol.ol_amount) > 200 ORDER BY total DESC, o.o_entry_d LIMIT 100;
-- Q6:
SELECT SUM(ol_amount) FROM order_line WHERE ol_delivery_d >= <since>
    AND ol_delivery_d < <now> AND ol_quantity BETWEEN 1 AND 100000;
\end{lstlisting}

\clearpage
\section{Invariant checks}
\label{app:checks}

Each scenario evaluates its checks at fixed points of the workflow, after a
merge, rebase, reset, or diff. Because the scenario wrote the rows itself, it
knows which must be visible on which branch, and a check compares that
expectation with what the system returns. A check is recorded as passed,
failed, or not applicable when its precondition did not arise (for example,
fewer than two merges succeeded in a round). The first failed invariant check is logged
and stops the run immediately. Table~\ref{tab:checks} lists the checks.

\begin{table}[!tp]
  \centering
  \caption{Invariant checks per scenario.}
   \label{tab:checks}
  \small
  \setlength{\tabcolsep}{4pt}
  \begin{tabularx}{\columnwidth}{@{}lX@{}}
    \toprule
    Check & Asserts \\
    \midrule
    S1.1 & A row written in the task's starting state is readable from every rollout leaf. \\
    S1.2 & A row that every rollout updates to a value of its own shows, on each leaf, that leaf's value: writes on one rollout are invisible to its siblings. \\
    S1.3 & A leaf cannot see rows written by another task's branches. \\
    S1.4 & The data diff of a leaf against the task's starting commit reports exactly the rows the rollout inserted and updated, and no deletions. \\
    S1.5 & The schema diff of a leaf against the commit it was forked from reports exactly the schema changes the rollout made. \\
    \midrule
    S2.1 & After the rejected candidate's compaction commit is reverted, the row that candidate wrote is gone from main. \\
    S2.2 & The row written by the alternative candidate is absent from main before, and present after, main is rebased onto that candidate and fast-forwarded. \\
    S2.3 & After the rebase, main holds exactly the rows of the candidates still retained: the chosen candidate of every other cycle and the alternative of each rejected cycle. \\
    \midrule
    S3.1 & A shared task row that every agent updates takes three distinct values on main: before a round's first merge, after it, and after the second. \\
    S3.2 & After every successful merge, that row carries the merging agent's value, as the conflict policy prescribes. \\
    \midrule
    S4.1 & The feature's tables never appear on main. \\
    S4.2a & A row inserted on main after a feature branch was created is invisible on the branch before its first rebase. \\
    S4.2b & The same row is visible on the branch after the rebase. \\
    S4.3a & The rebase that meets the schema conflict (main and the branch added a column of the same name with different types) fails naming a schema conflict and leaves the branch intact, or succeeds with both columns present. \\
    S4.3b & After the branch renames its column, it incorporates main, by rebase or by merge, with its own rows, main's column, and every migration main applied. \\
    S4.4 & Every rebase keeps both sides: the branch's tables, column, and rows, and every migration main applied. \\
    \midrule
    S5.1 & The bad deployment's log row is absent on an investigation branch created from a commit before it. \\
    S5.2 & The bad deployment's log row is absent on main after the hard reset. \\
    S5.3 & After the reset, the schema diff from the recovery commit to main reports no change. \\
    S5.4 & The column the bad deployment dropped is back on main with its values. \\
    S5.5a & Right after the reset, the data diff from the recovery commit to main reports no change. \\
    S5.5b & After one further deployment on main (one row inserted, one updated, committed), the same diff reports exactly one added and one modified row. \\
    \midrule
    S6.1 & A batch's manifest row is invisible on main until the batch is merged, and visible after. \\
    S6.2 & A reset restores exactly the orders the batch had loaded up to the target commit. \\
    S6.3 & After each merge, the derived tables on main equal those computed from the seed data plus the merged batch's orders. \\
    S6.4 & The merge carries every order row the batch loaded to main. \\
    \bottomrule
  \end{tabularx}
\end{table}

\section{Microbenchmark grid}
\label{app:micro-grid}

\begin{figure*}[t]
  \centering
  \includegraphics[width=\textwidth]{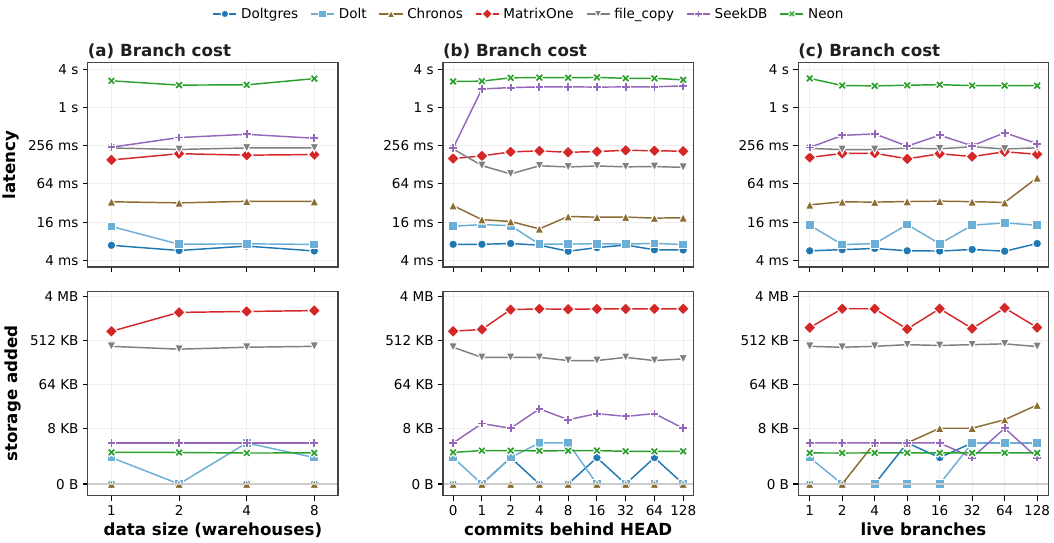}
  \caption{Branch against (a) data size, (b) the age of the source commit, and (c) live branches.}
  \label{fig:micro-all-branch}
  \par\medskip
  \begin{minipage}{\columnwidth}
    \centering
    \includegraphics[width=\linewidth]{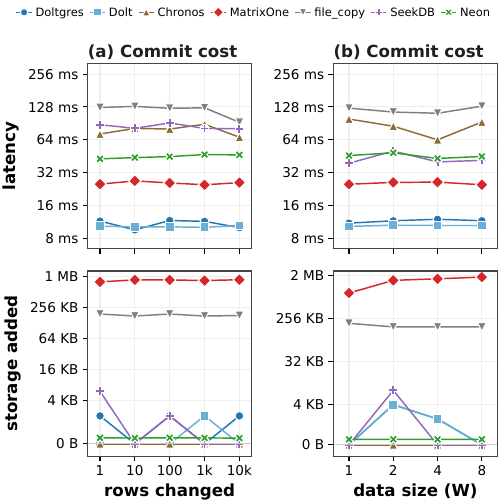}
    \caption{Commit against (a) rows changed and (b) data size.}
    \label{fig:micro-all-commit}
  \end{minipage}
\end{figure*}

\begin{figure*}[p]
  \centering
  \begin{minipage}[t]{\columnwidth}
    \centering
    \includegraphics[width=\linewidth]{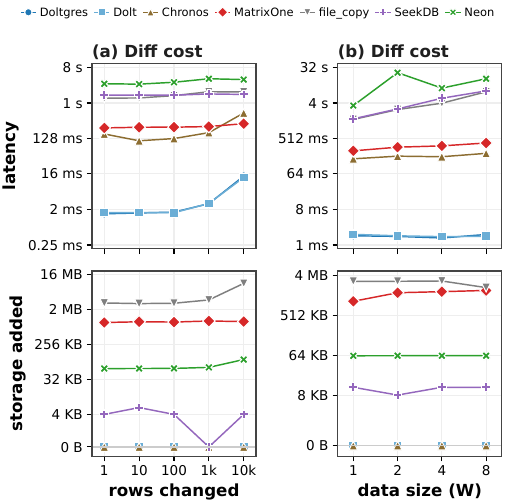}
    \caption{Diff against (a) rows changed and (b) data size.}
    \label{fig:micro-all-diff}
  \end{minipage}\hfill
  \begin{minipage}[t]{\columnwidth}
    \centering
    \includegraphics[width=\linewidth]{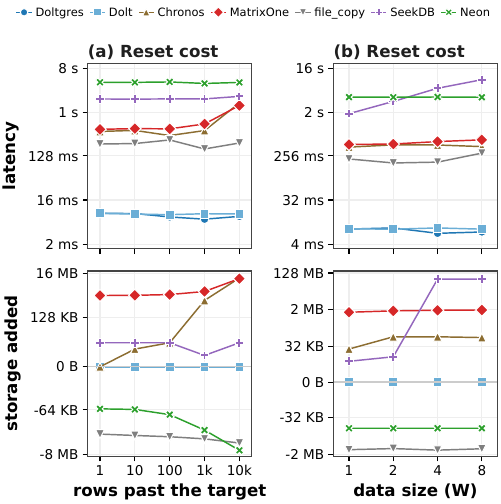}
    \caption{Reset against (a) rows written past the target and (b) data size.}
    \label{fig:micro-all-reset}
  \end{minipage}
  \par\medskip
  \hfill\begin{minipage}[t]{\columnwidth}
    \centering
    \includegraphics[width=\linewidth]{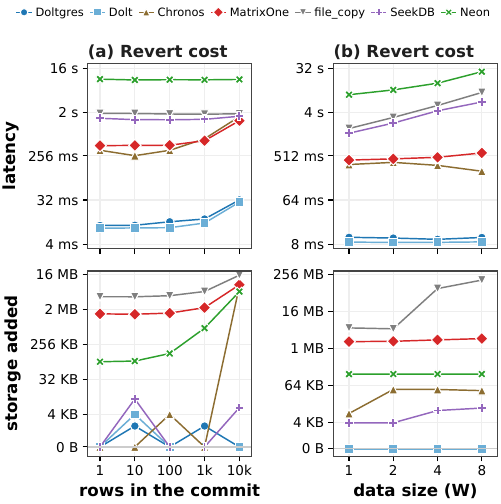}
    \caption{Revert against (a) rows in the reverted commit and (b) data size.}
    \label{fig:micro-all-revert}
  \end{minipage}
\end{figure*}

\begin{figure*}[t]
  \centering
  \includegraphics[width=\textwidth]{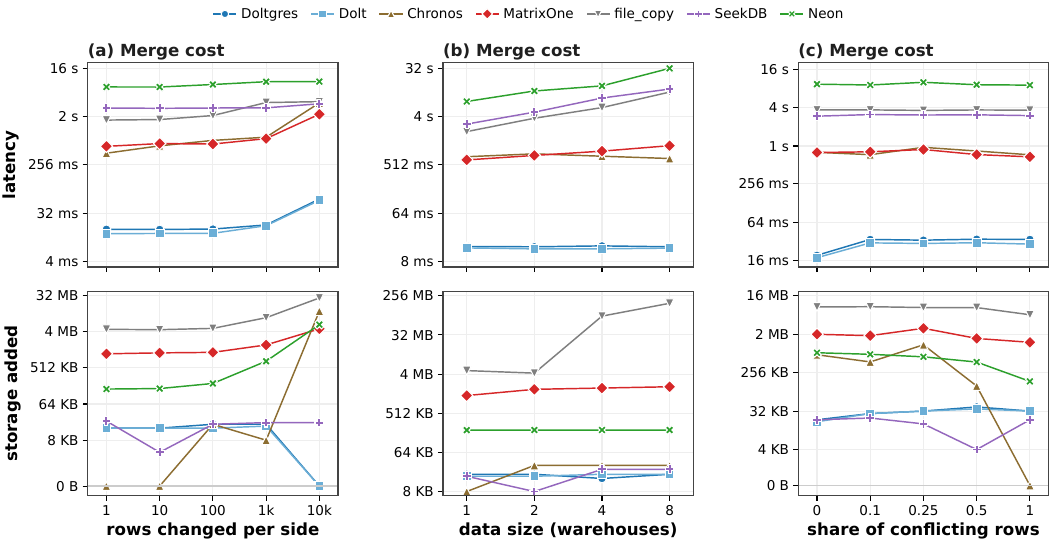}
  \caption{Merge against (a) rows changed per side, (b) data size, and (c) the share of conflicting rows at 1,000 rows per side.}
  \label{fig:micro-all-merge}
\end{figure*}

\begin{figure*}[t]
  \centering
  \includegraphics[width=\textwidth]{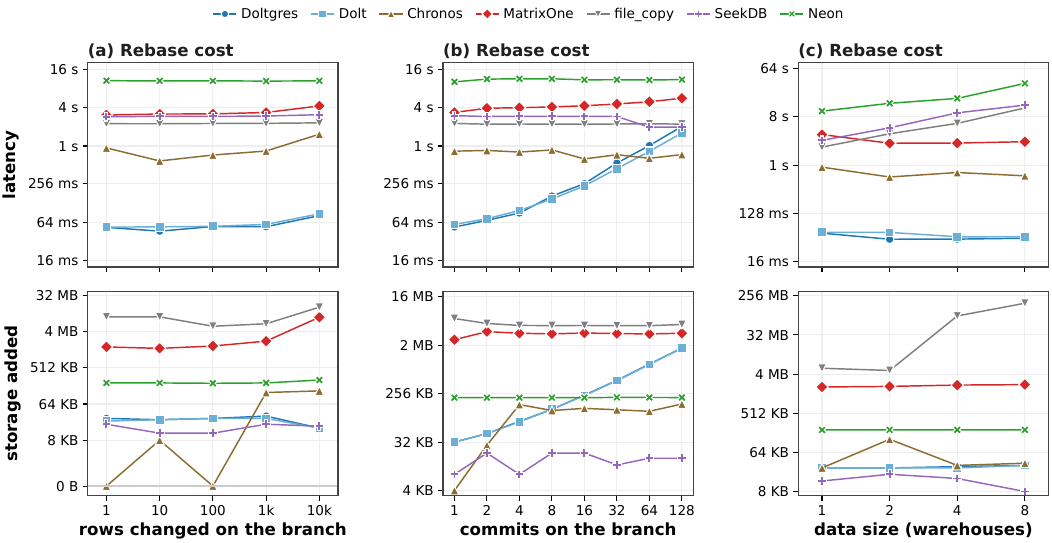}
  \caption{Rebase against (a) rows changed on the branch, (b) number of commits, with 1,000 changed rows in total, and (c) data size.}
  \label{fig:micro-all-rebase}
\end{figure*}

\begin{figure*}[t]
  \centering
  \includegraphics[width=\textwidth]{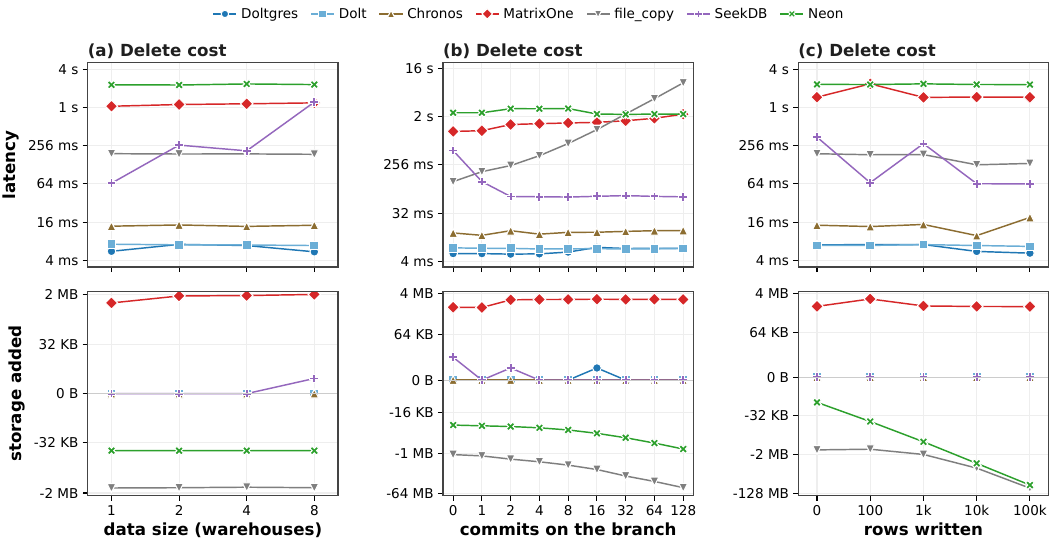}
  \caption{Delete against (a) data size, (b) commits on the branch, and (c) rows written on it.}
  \label{fig:micro-all-delete}
\end{figure*}

Table~\ref{tab:micro-grid} lists every (operation, condition) pair the
microbenchmark of Section~\ref{sec:eval:rq2} measures. Each pair varies
one condition while the others stay at the base point: $W=1$, 100 changed
rows, the source commit at the head, one live branch, one commit on the
branch, 100 rows written on it, an upstream moved by 100 rows, no
conflicting rows, and 100 rows written past a reset's target. Counts step
by powers of two and row counts by decades. Every pair was run on all
seven systems; Section~\ref{sec:eval:rq2} discusses six of them, and the
last row is the parallel-deletion experiment of Section~\ref{sec:eval:rq2}.
Figures~\ref{fig:micro-all-branch} to~\ref{fig:micro-all-delete} show the
20 single-operation pairs, one figure per operation: latency above storage
added, one panel per condition, medians of the ten timed reps on base-2
axes. The parallel-deletion pair is shown separately in
Figure~\ref{fig:micro-delete-parallel} as batch wall-clock elapsed time,
using the median of three timed reps.

\begin{table}[t]
  \centering
  \caption{The microbenchmark grid: one (operation, condition) pair per
    row, and the figure panel that plots it. Single-operation panels show
    latency and storage on every system; the parallel-deletion plot shows
    batch wall-clock elapsed time. $^\dagger$at 1,000 rows per side;
    $^\ddagger$with 1,000 changed rows in total.}
  \label{tab:micro-grid}
  \footnotesize
  \setlength{\tabcolsep}{3pt}
  \begin{tabular}{@{}llll@{}}
    \toprule
    Operation               & Condition                           & Values                 & Figure                          \\
    \midrule
    \multirow{3}{*}{branch} & data size $W$                       & 1, 2, 4, 8             & \ref{fig:micro-all-branch}(a)   \\
                            & commits behind the head             & 0, 1, 2, 4, \dots, 128 & \ref{fig:micro-all-branch}(b)       \\
                            & live branches                       & 1, 2, 4, \dots, 128    & \ref{fig:micro-all-branch}(c)       \\
    \midrule
    \multirow{2}{*}{commit} & rows changed                        & 1, 10, \dots, 10,000   & \ref{fig:micro-all-commit}(a)          \\
                            & data size $W$                       & 1, 2, 4, 8             & \ref{fig:micro-all-commit}(b)   \\
    \midrule
    \multirow{2}{*}{diff}   & rows changed                        & 1, 10, \dots, 10,000   & \ref{fig:micro-all-diff}(a)     \\
                            & data size $W$                       & 1, 2, 4, 8             & \ref{fig:micro-all-diff}(b)     \\
    \midrule
    \multirow{3}{*}{merge}  & rows changed per side               & 1, 10, \dots, 10,000   & \ref{fig:micro-all-merge}(a)    \\
                            & data size $W$                       & 1, 2, 4, 8             & \ref{fig:micro-all-merge}(b)          \\
                            & share of conflicting rows$^\dagger$ & 0, 0.1, 0.25, 0.5, 1   & \ref{fig:micro-all-merge}(c)    \\
    \midrule
    \multirow{3}{*}{rebase} & rows changed on the branch          & 1, 10, \dots, 10,000   & \ref{fig:micro-all-rebase}(a)   \\
                            & commits on the branch$^\ddagger$    & 1, 2, 4, \dots, 128    & \ref{fig:micro-all-rebase}(b)          \\
                            & data size $W$                       & 1, 2, 4, 8             & \ref{fig:micro-all-rebase}(c)   \\
    \midrule
    \multirow{2}{*}{reset}  & rows written past the target        & 1, 10, \dots, 10,000   & \ref{fig:micro-all-reset}(a)    \\
                            & data size $W$                       & 1, 2, 4, 8             & \ref{fig:micro-all-reset}(b)    \\
    \midrule
    \multirow{2}{*}{revert} & rows in the reverted commit         & 1, 10, \dots, 10,000   & \ref{fig:micro-all-revert}(a)   \\
                            & data size $W$                       & 1, 2, 4, 8             & \ref{fig:micro-all-revert}(b)   \\
    \midrule
    \multirow{4}{*}{delete} & data size $W$                       & 1, 2, 4, 8             & \ref{fig:micro-all-delete}(a)   \\
                            & commits on the branch               & 0, 1, 2, 4, \dots, 128 & \ref{fig:micro-all-delete}(b)          \\
                            & rows written on the branch          & 0, 100, \dots, 100,000 & \ref{fig:micro-all-delete}(c)   \\
                            & branches deleted at once            & 1, 2, 4, \dots, 32     & \ref{fig:micro-delete-parallel} \\
    \bottomrule
  \end{tabular}
\end{table}

\end{document}